\documentclass[a4paper,11pt]{article}
\usepackage{jheppub}
\makeatletter
\gdef\@fpheader{}
\makeatother
\usepackage{orcidlink}
\usepackage{booktabs}
\usepackage{lineno}
\usepackage{mathtools}
\usepackage{physics}
\usepackage{hyperref}
\usepackage{enumitem}
\usepackage{xcolor}
\usepackage[normalem]{ulem}
\usepackage{dsfont}
\usepackage{comment}

\makeatletter
\newcommand{\biggg}{\bBigg@{3}}

\title{The Odd-Intrinsic-Parity Sector of\\
High-Energy Meson Scattering in Holographic QCD}

\author[a]{Jyotirmoy Barman\,\orcidlink{0009-0009-3392-8220},}
\author[b]{Ung Nguyen\,\orcidlink{0009-0006-4948-7907},}
\author[c]{\\Jasper Nongmaithem\,\orcidlink{0009-0006-9707-6993},}
\author[d]{\mbox{and Bartosz Pyszkowski\,\orcidlink{0009-0004-3144-1842}}}

\affiliation[a]{International Centre for Theoretical Sciences,\\
560089 Bengaluru, Karnataka, India}
\affiliation[b]{Center for Gravitational Physics and Quantum Information,\\
Yukawa Institute for Theoretical Physics, Kyoto University,\\
Kitashirakawa Oiwakecho, Sakyo-ku, Kyoto 606-8502, Japan}
\affiliation[c]{Department of Physics and Astronomy,\\
National Institute of Technology, Rourkela 769008, India}
\affiliation[d]{Independent Researcher,\\
Madali\'nskiego 23A, 02-513 Warsaw, Poland}

\emailAdd{jyotirmoy.barman@icts.res.in}
\emailAdd{nguyen@yukawa.kyoto-u.ac.jp}
\emailAdd{524ph6005@nitrkl.ac.in}
\emailAdd{bart.pyszkowski@icloud.com}

\abstract{We extend the ansatz of \cite{Armoni:2024gqv} from the even- to the odd-intrinsic-parity sector of high-energy fixed-angle scattering of low-lying mesons in a bottom-up holographic model. Our ansatz takes as input the odd-intrinsic-parity part of the Minkowski-space four-point amplitude of Yang--Mills--Chern--Simons theory, dressed with the Veneziano factor of open superstring theory. We show that this input admits a superstring realisation on D8-branes, where our calculation of the four-gauge-boson disk amplitude reproduces the proposed form at linear order in a constant Ramond--Ramond four-form flux. Our results for the scattering of four mesons agree with the leading power of the generalised constituent counting rule of QCD when exactly one meson is transversely polarised. We also examine the validity of the Polchinski--Strassler approximation underlying our ansatz in a field-theory toy model. 
In particular, we find that between the poles of the exact toy-model amplitude, the error in the real part of the approximation is typically of the order of its imaginary part.}

\begin{document}
\begin{flushright}
    YITP-26-197
\end{flushright}

\maketitle
\flushbottom

\clearpage

\section{Introduction} \label{sec-1}

The holographic approach to QCD is a modern attempt to realise the original idea of a~string theory of hadrons (for reviews, see \cite{Erdmenger:2007cm, Kim:2012ey, Ammon:2015wua, Cappiello:2026mzp}). In particular, the D4/D8 model~\cite{Witten:1998zw, Sakai:2004cn} aims to describe massless QCD for $N_c \gg 1$, $N_f \ll N_c$, and 't Hooft coupling $\lambda \gg 1$, capturing features such as confinement, chiral symmetry breaking, and the chiral anomaly. As a model of QCD, however, it only describes low-energy phenomena, since it ceases to be dual to a four-dimensional theory in the UV. Owing to asymptotic freedom, a string dual of QCD should in any case be strongly curved there. Bottom-up holographic models instead mimic the near-conformal UV of QCD with a weakly curved AdS geometry \cite{Erlich:2005qh, DaRold:2005mxj}, and let us explore how a string description may bridge the IR and UV regimes.

High-energy fixed-angle scattering of hadrons (with Mandelstam variables $s, |t| \to \infty$ at fixed $t/s$ for 2-to-2 processes) is sensitive to both regimes. Polchinski and Strassler \cite{Polchinski:2001tt} proposed to describe such scattering of scalar glueballs in confining theories by superstring scattering in the dual asymptotically AdS$_5$ (AAdS$_5$) spaces. They found that these curved backgrounds turn the exponential suppression of string amplitudes in Minkowski space into a power-law fall-off in $s$, in line with the constituent counting rule of QCD \cite{Matveev:1973ra, Brodsky:1973kr}.

In this paper, we study 2-to-2 scattering of mesons in the odd-intrinsic-parity sector, extending \cite{Armoni:2024gqv}, which generalised the Polchinski--Strassler analysis to even intrinsic parity. We work at tree level in a bottom-up model on an AAdS$_5$ space of curvature radius $R_5$, with $\alpha'/R_5^2 \ll 1$. As in \cite{Armoni:2024gqv}, our ansatz takes a Minkowski-space amplitude as input. There, this was the tree-level open-superstring amplitude of four gauge bosons. Since it contributes only to the even-intrinsic-parity sector, no obvious candidate exists in our case. We therefore propose a four-point amplitude from five-dimensional Yang--Mills--Chern--Simons (YM--CS) theory, dressed with the same open-superstring Veneziano factor as in~\cite{Armoni:2024gqv}. We also show that this amplitude is reproduced by the disk amplitude of four gauge bosons on D8-branes at first order in a constant Ramond--Ramond (RR) four-form flux, so that our input itself is a genuine superstring amplitude.

Our odd-intrinsic-parity amplitudes with $n_T$ transversely polarised mesons scale as $s^{-2 - n_T/2}$ in the high-energy fixed-angle regime. This partly agrees with the generalised constituent counting rule of perturbative QCD (pQCD) \cite{Ji:2003fw}:
\begin{equation} \label{eq-1-ccr}
    \mathcal{A} \sim s^{2 - \frac{1}{2} \sum_i (n_i + |l_{z, i}|)},
\end{equation}
where the $i$-th meson has at least $n_i$ constituents with orbital angular momentum $l_{z,i}$ along its direction of motion. Our scaling agrees with pQCD when $n_i = 2$, $|l_{z,i}| = 1$ for transverse mesons, and $l_{z,i} = 0$ otherwise. This is the leading pQCD power for $n_T = 1$, as in $\pi \pi \to \pi \omega$. For larger $n_T$, pQCD also allows a slower fall-off with $l_{z,i} = 0$ for transverse mesons, through operators without counterpart in our model, such as the tensor operator~$\bar{q} [\gamma^\mu, \gamma^\nu] q$.  

As in earlier applications of the Polchinski--Strassler approximation~\cite{Andreev:2004sy, Bianchi:2021sug, Armoni:2025dfq, Pyszkowski:2026ojl}, our ansatz leads to branch cuts in $s$, where only simple poles are expected at tree level. In a toy model in \hyperref[appex-A]{Appendix A}, we find that this approximation holds along the cut only for averages over~$s$. At fixed $s$, even away from the poles, the imaginary part of the approximate amplitude sets the typical error in its real part. We discuss the implications of these findings in \hyperref[sec-5]{Section 5}.

This paper is organised as follows. In \hyperref[sec-2]{Section 2}, we introduce our bottom-up model, which extends that of \cite{Armoni:2024gqv}. In \hyperref[sec-3]{Section 3}, we review the Polchinski--Strassler proposal for glueballs \cite{Polchinski:2001tt} and mesons in the even-intrinsic-parity sector \cite{Armoni:2024gqv}, then present our ansatz for the odd sector and compare its $s$-scaling with \eqref{eq-1-ccr}. In \hyperref[sec-4]{Section 4}, we present a superstring amplitude with RR flux that reproduces the input of our ansatz. In \hyperref[sec-5]{Section 5}, we summarise our findings and outline future directions. Appendices \hyperref[appex-A]{A}, \hyperref[appex-B]{B}, and \hyperref[appex-C]{C} contain, respectively, a toy-model study of the Polchinski--Strassler approximation and its branch cuts, a brief derivation of the YM--CS four-point amplitude used in our ansatz, and the derivation of the disk amplitude of \hyperref[sec-4]{Section 4}. The ansatz of \hyperref[sec-3-2]{Section 3.2} was already sketched in \cite{Pyszkowski:2026ojl}.

\subsection*{Conventions and Notation}

We work in natural units with $c = \hbar = 1$ and adopt the mostly-plus metric signature. The metric $g_{MN}$ is reserved for curved spaces, while $\eta_{\mu\nu}$ denotes the Minkowski metric. Lowercase Greek indices run from 0 to 3, while uppercase Latin indices are reserved for higher-dimensional spaces. The Levi-Civita symbol $\epsilon^{MNPQR}$ is normalised by $\epsilon^{01234} = 1$. All external momenta are treated as incoming. For 2-to-2 scattering with initial momenta $k^{(1)}$ and $k^{(2)}$ and final momenta $k^{(3)}$ and $k^{(4)}$, the Mandelstam variables are:
\begin{equation} \label{eq-1-Mandelstam}
    s = -\big( k^{(1)} + k^{(2)} \big)^2, \qquad
    t = -\big( k^{(2)} + k^{(3)} \big)^2, \qquad
    u = -\big( k^{(1)} + k^{(3)} \big)^2.
\end{equation}


\section{A Holographic QCD Model} \label{sec-2}

In this section, we introduce the bottom-up holographic QCD model on which our analysis is based. The model describes massless pseudoscalar mesons and a tower of massive vector and axial-vector mesons as modes of a five-dimensional gauge field in an AAdS$_5$ space. The model we consider extends that of \cite{Armoni:2024gqv} by adding a five-dimensional CS term to its low-energy effective theory, thereby allowing us to study odd-intrinsic-parity processes.

The low-energy effective theory of our model has a YM--CS structure reminiscent of the D4/D8 model \cite{Sakai:2004cn}. Concretely, we take this effective theory to be a $\mathrm{U}(N_f)$ gauge theory with a CS term in an AAdS$_5$ space:
\begin{align} \label{eq-2-action}
    S \sim &- \frac{\kappa_1}{2} \int d^{4}x dw \sqrt{-g} \, \operatorname{tr} \Big[ g^{MN} g^{PQ} F_{MP} F_{NQ} \Big] + \kappa_2 \int_{M_5} \omega_{5}(A) \nonumber \\
    \begin{split}
    = &-\kappa_1 \int d^{4}x dw \sqrt{-g} \, \operatorname{tr} \Bigg[ \frac{h(w)}{2} \, \eta^{\mu\nu} \eta^{\rho\sigma} F_{\mu\rho} F_{\nu\sigma} + k(w) \, \eta^{\mu\nu} F_{\mu w} F_{\nu w} \Bigg] \\
    &+ \kappa_2 \int_{M_5} \operatorname{tr} \Bigg[ A (dA)^2 + \frac{3i}{2} A^3 dA - \frac{3}{5} A^5 \Bigg],
    \end{split}
\end{align}
where $A = A_M dx^M$ is the $\mathrm{U}(N_f)$ gauge field and $F = dA + i A^2 = \frac{1}{2} F_{MN} dx^M \wedge dx^N$ denotes its field strength.\footnote{We use $A_M = A_{M}^{a} T^a$ with the Hermitian generators $T^a$ normalised by $\operatorname{tr}(T^a T^b) = \tfrac{1}{2} \delta^{ab}$.} The coordinates $x^M = (x^{\mu}, w)$, with $x^4 = w$, parameterise the AAdS$_5$ space, whose metric we take to be of the form:
\begin{equation} \label{eq-2-metric}
    ds^2 = g_{MN} dx^M dx^N = a(w) \, \eta_{\mu\nu} dx^\mu dx^\nu + b(w) \, dw^2, \qquad
    -\infty < w < +\infty.
\end{equation}
The functions $h(w)$ and $k(w)$ in \eqref{eq-2-action} are defined by:
\begin{equation}\label{eq-2-hk-def}
    h(w) = \frac{1}{a^{2}(w)}, \qquad
    k(w) = \frac{1}{a(w) \, b(w)}.
\end{equation}
Following \cite{Armoni:2024gqv}, we assume that the metric components $a(w)$ and $b(w)$ are non-singular, positive, and even in $w$, and that the metric \eqref{eq-2-metric} approaches that of AdS$_5$ as $w \to \pm \infty$. In the UV-region ($w \to \pm \infty$), $a(w)$, $b(w)$, and $\sqrt{-g}$ then behave as follows:
\begin{equation} \label{eq-2-UV}
   a(w) \sim \frac{w^2}{R_5^2}, \qquad
   b(w) \sim \frac{R_5^2}{w^2}, \qquad
   \sqrt{-g} \sim \frac{|w|^3}{R_5^3}.
\end{equation}

Since our model is bottom-up, $\kappa_1$ and $\kappa_2$ are not fixed by a string dual, although their values can be motivated by comparison with top-down holographic models or with QCD. In particular, requiring the CS term in \eqref{eq-2-action} to reproduce the QCD chiral anomaly fixes $\kappa_2$ uniquely \cite{Wess:1971yu, Witten:1983tw, Sakai:2004cn}, while $\kappa_1$ admits at least two choices. Extrapolating from the D4/D8 model suggests $\kappa_{1}^{A}$ below, whereas matching the flavour vector-current two-point function at large Euclidean momentum to pQCD gives $\kappa_{1}^{B}$ below \cite{Erlich:2005qh, DaRold:2005mxj}. In~our~conventions,~this~gives:
\begin{equation}
    \kappa_{1}^{A} \propto \frac{R_5}{\alpha'} \, \frac{N_c}{24\pi^2}, \qquad
    \kappa_{1}^{B} = \frac{1}{R_5} \, \frac{N_c}{24\pi^2}, \qquad
    \kappa_2 = \frac{N_c}{24\pi^2}.
\end{equation}
The two choices for $\kappa_1$ differ in the size of the ratio $\kappa_2/(\kappa_1 \sqrt{\alpha'})$, which is of order $\sqrt{\alpha'}/R_5$ for $\kappa_{1}^{A}$ and $R_5/\sqrt{\alpha'}$ for $\kappa_{1}^{B}$. This difference matters at least for how we motivate the ansatz for our meson scattering amplitudes in \hyperref[sec-4]{Section 4}, where we neglect higher orders in the RR flux, which is justified only if the ratio $\kappa_2/(\kappa_1 \sqrt{\alpha'})$ is small. We therefore set $\kappa_1 = \kappa_{1}^{A}$ from here on.\footnote{We omit the numerical prefactor in $\kappa_{1}^{A}$, since it only changes the overall normalisation of the even- and odd-intrinsic-parity amplitudes, which is not relevant for us.}

Following \cite{Armoni:2024gqv}, we dimensionally reduce \eqref{eq-2-action} by expanding $A_M$ in the complete sets of modes $\{\psi_{n}(w)\}_{n \geq 1}$ and $\{\phi_{n}(w)\}_{n \geq 0}$:
\begin{equation} \label{eq-2-KK}
    A_{\mu}(x^\mu, w) = \sum_{n=1}^{\infty} B_{\mu}^{(n)}(x^\mu) \, \psi_{n}(w), \qquad
    A_{w}(x^\mu, w) = \sum_{n=0}^{\infty} \varphi^{(n)}(x^\mu) \, \phi_{n}(w).
\end{equation}
Here, $B_{\mu}^{(n)}$ form a tower of massive states alternating between vector and axial-vector ones, whereas the states $\varphi^{(n)}$ with $n \geq 1$ are the would-be Nambu--Goldstone (NG) bosons eaten by the $B_{\mu}^{(n)}$ through the Stueckelberg mechanism. The remaining zero mode $\varphi^{(0)}$ is massless and gives the NG bosons of the chiral symmetry breaking $\mathrm{U}(N_f)_L \times \mathrm{U}(N_f)_R \to \mathrm{U}(N_f)_V$. To be explicit, we take $N_f = 2$ and split the lightest modes into isoscalars and isovectors:\footnote{Note that for $N_f = 1$, charge conjugation forbids odd-intrinsic-parity scattering of four mesons.}
\begin{equation} \label{eq-2-flavour}
    \varphi^{(0)} = \eta \, T^0 + \pi^a \, T^a, \qquad
    B_{\mu}^{(1)} = \omega_\mu \, T^0 + \rho_{\mu}^{a} \, T^a, \qquad
    B_{\mu}^{(2)} = f_{1\mu} \, T^0 + a_{1\mu}^a \, T^a,
\end{equation}
where $T^0 = \frac{1}{2} \mathbf{1}$ and $T^a = \frac{1}{2} \sigma^a$, with $\sigma^a$ denoting the Pauli matrices. In our model, the~isoscalars $\eta$, $\omega$, and $f_1$ are degenerate with the isovectors $\pi$, $\rho$, and $a_1$, respectively. Hence, $\eta$ is massless, as in large-$N_c$ QCD, where the axial anomaly is suppressed \cite{Witten:1979vv, Veneziano:1979ec}.

To obtain a canonically normalised four-dimensional action describing our mesons, we impose the following orthonormality conditions on $\psi_{n}(w)$ and $\phi_{n}(w)$:
\begin{equation} \label{eq-2-ortho}
    \kappa_1 \int dw \sqrt{-g} \, h(w) \, \psi_{n}(w) \psi_{m}(w) = \delta_{nm}, \qquad
    \kappa_1 \int dw \sqrt{-g} \, k(w) \, \phi_{n}(w) \phi_{m}(w) = \delta_{nm}.
\end{equation}
We further choose $\psi_{n}(w)$ and $\phi_{n}(w)$ for $n \geq 1$ to satisfy:
\begin{equation} \label{eq-2-dcon}
    \frac{1}{\sqrt{-g} \, h(w)} \, \partial_w \Big( \sqrt{-g} \, k(w) \, \partial_w \psi_{n}(w) \Big) = -m_n^2 \, \psi_{n}(w), \qquad
    \partial_w \psi_{n}(w) = m_n \, \phi_{n}(w),
\end{equation}
where $m_n$ is the mass of the $n$-th meson $B_{\mu}^{(n)}$, while $\phi_{0}(w)$ satisfies:
\begin{equation} \label{eq-2-dphi0}
    \partial_w \Big( \sqrt{-g} \, k(w) \, \phi_{0}(w) \Big) = 0.
\end{equation}
For the analysis in \hyperref[sec-3]{Section 3}, we mainly need the following wavefunctions: 
\begin{gather}
    \psi_{\pi}(w) \coloneqq \phi_{0}(w) \propto \frac{1}{\sqrt{-g} \, k(w)} \sim \frac{R_{5}^{3}}{|w|^3}, \label{eq-2-pion} \\
    \psi_{\rho}(w) \coloneqq \psi_{1}(w) \sim \frac{R_{5}^{2}}{w^{2}}, \qquad
    \psi_{a_1}(w) \coloneqq \psi_{2}(w) \sim \operatorname{sgn}(w) \, \frac{R_{5}^{2}}{w^2}, \label{eq-2-vector}
\end{gather}
where $\sim$ denotes the leading behaviour in the UV-region, and we suppressed normalisation factors, each scaling as $1/\sqrt{\kappa_1}$. Note that each isoscalar in \eqref{eq-2-flavour} has the same wavefunction as its isovector partner, i.e. $\psi_{\eta}(w) = \psi_{\pi}(w)$, $\psi_{\omega}(w) = \psi_{\rho}(w)$, and $\psi_{f_1}(w) = \psi_{a_1}(w)$.

We now discuss how parity, intrinsic parity, and charge conjugation act in our model, as they classify and constrain our amplitudes in \hyperref[sec-3]{Section 3}. Parity takes $\vec{x} \to -\vec{x}$ and exchanges the left- and right-handed flavour sectors. It combines naive parity, which only takes $\vec{x} \to -\vec{x}$, with intrinsic parity, neither of which is a symmetry of QCD on its own. In~our model, parity acts as $(x^0, \vec{x}, w) \to (x^0, -\vec{x}, -w)$ and leaves \eqref{eq-2-action} invariant (see also~\cite{Sakai:2004cn}). Intrinsic parity instead acts by taking only $w \to -w$:
\begin{equation} \label{eq-2-w-reflection}
    A_{\mu}(x^\mu, w) \to A_{\mu}(x^\mu, -w), \qquad
    A_{w}(x^\mu, w) \to -A_{w}(x^{\mu}, -w).
\end{equation}
Under this reflection, the modes transform as $B_{\mu}^{(n)} \to (-1)^{n+1} B_{\mu}^{(n)}$ and $\varphi^{(0)} \to -\varphi^{(0)}$, since $\psi_{n}(-w) = (-1)^{n+1} \psi_{n}(w)$ and $\phi_{0}(-w) = \phi_{0}(w)$. Intrinsic parity is thus even for vector mesons and odd for pseudoscalar and axial-vector mesons, matching its value $P (-1)^J$ in QCD for a meson of spin $J$ and parity $P$. Likewise, the YM term in \eqref{eq-2-action} is even, while the CS term is odd, since $\omega_5$ is a top form and $w \to -w$ reverses the orientation of $M_5$. The CS term therefore breaks intrinsic parity and generates the odd-intrinsic-parity sector. Finally, charge conjugation acts as:
\begin{equation} \label{eq-2-C}
    A_{\mu}(x^\mu, w) \to -A_{\mu}^{T}(x^\mu, -w), \qquad
    A_{w}(x^\mu, w) \to A_{w}^{T}(x^\mu, -w),
\end{equation}
which combines \eqref{eq-2-w-reflection} with $A_M \to -A_{M}^{T}$ and also leaves \eqref{eq-2-action} invariant. For $N_f = 2$, following \eqref{eq-2-C} with the isospin rotation $e^{i \pi T^a}$ for $a = 2$ gives $G$-parity, under which each isospin multiplet has a definite sign.


\section{High-Energy Fixed-Angle Scattering in Holography} \label{sec-3}

In this section, we construct an ansatz for odd-intrinsic-parity processes with four mesons in the high-energy fixed-angle regime. In \hyperref[sec-3-1]{Section 3.1}, we review the Polchinski--Strassler proposal for glueballs \cite{Polchinski:2001tt} and its generalisation to even-intrinsic-parity meson processes~\cite{Armoni:2024gqv}. In \hyperref[sec-3-2]{Section 3.2}, we present our odd-intrinsic-parity ansatz. In \hyperref[sec-3-3]{Section 3.3}, we derive its leading $s$-scaling from a power-counting argument and compare it with the generalised constituent counting rule. This argument does not rely on the explicit form of our ansatz.


\subsection{The Polchinski--Strassler Proposal and Its Generalisation} \label{sec-3-1}

Polchinski and Strassler used holography to relate the high-energy fixed-angle scattering in~confining theories with a strongly coupled UV fixed point to superstring scattering in~dual AAdS$_5 \times X_5$ supergravity backgrounds, with $X_5$ a compact space \cite{Polchinski:2001tt}. They proposed that, in this regime, the tree-level $n$-point scalar glueball amplitude $\mathcal{A}_n$ is:
\begin{equation} \label{eq-3-PS}
    \mathcal{A}_n \Big( k_{\mu}^{(i)} \Big) = \int dw \, \sqrt{-g} \times \widetilde{\mathcal S}_n \Big( k_{\mu}^{(i)} \Big) \times \prod_{i=1}^{n} \psi^{(i)}(w),
\end{equation}
where $k_{\mu}^{(i)}$ for $i = 1, \ldots, n$ are the four-dimensional momenta of the external glueballs, $\psi^{(i)}(w)$ are their wavefunctions, and $\widetilde{\mathcal S}_n$ is obtained from the tree-level $n$-dilaton superstring amplitude $\mathcal{S}_n$ in effectively five-dimensional Minkowski spacetime with the metric replaced by the AAdS$_5$ metric \eqref{eq-2-metric}. The integral over $X_5$ gives only an overall constant, since we restrict our analysis to $X_5$-singlet glueballs. More importantly, the only momenta in $\widetilde{\mathcal S}_n$ are $k_{\mu}^{(i)}$, since transverse momentum components are argued to be negligible for $\alpha'/R_{5}^{2} \ll 1$~\cite{Polchinski:2001tt}. We discuss this approximation and its subtleties further at the end of this subsection.

In \eqref{eq-3-PS}, $\widetilde{\mathcal S}_n$ depends only on the scattering angles and the redshifted Mandelstam variable $\tilde{s} = s/a(w)$. In the UV-region \eqref{eq-2-UV}, $\alpha' \tilde{s} \sim 1/w_{\ast}^2$, with $w_{\ast} \coloneqq w/(R_5 \sqrt{\alpha' s})$. Polchinski and Strassler noted that, in the high-energy fixed-angle regime, the integrand in \eqref{eq-3-PS} is suppressed by the exponential softness of $\widetilde{\mathcal S}_n$ for $|w_{\ast}| \ll 1$ and by the fall-off of the wavefunctions for $|w_{\ast}| \gg 1$, so that $|w_{\ast}| \sim \mathcal{O}(1)$ dominates (the same will hold for our meson amplitudes). They then derived $\mathcal{A}_n \sim s^{2 - \sum_i \Delta^{(i)}/2}$, where $\Delta^{(i)}$ is the lowest dimension of an operator that creates the $i$-th glueball. Dilaton modes have $\Delta = 4$, which gives $\mathcal{A}_n \sim s^{2-2n}$, whereas the constituent counting rule gives $\mathcal{A}_n \sim s^{2-n}$, since the glueballs we consider contain at least two gluons. They also argued that, for spin-$J$ operators, $\Delta$ is replaced by the twist $\tau = \Delta - J$, which is 2 for the spin-2 stress tensor. Since the scalar modes of the bulk metric, which is dual to the stress tensor, can mix with the dilaton, their lower-twist contributions may restore $\mathcal{A}_n \sim s^{2-n}$ \cite{Polchinski:2001tt} (see also \cite{Bianchi:2021sug}).

In \cite{Armoni:2024gqv}, the proposal \eqref{eq-3-PS} was generalised to the even-intrinsic-parity sector of the model from \hyperref[sec-2]{Section 2}. For $\mathrm{U}(N_f)$ mesons, the proposed flavour-ordered four-point amplitude is:
\begin{equation} \label{eq-3-genPS}
    \mathcal{A}_+ \Big( k_{\mu}^{(i)}, \zeta_{\mu}^{(i)} \Big) = \int dw \sqrt{-g} \times \widetilde{\mathcal S}_+ \Big( p_{M}^{(i)}, \zeta_{M}^{(i)} \Big) \times \prod_{i=1}^{4} \psi^{(i)}(w).
\end{equation}
Here, $\widetilde{\mathcal S}_+$ is a differential operator obtained from the Minkowski-space tree-level amplitude $\mathcal{S}_+$ of four open-superstring gauge bosons with momenta $p_{M}^{(i)}$ and polarisations $\zeta_{M}^{(i)}$ by applying rules (\textbf{i})--(\textbf{iii}) below. Unlike in \eqref{eq-3-PS}, the components $p_{w}^{(i)}$ must be partly kept in $\widetilde{\mathcal S}_+$ for $\mathcal{A}_+$ to satisfy the NG boson equivalence theorem, as we discuss after \eqref{eq-3-pscaling}.

The amplitude $\mathcal{S}_+$ for the $(1, 2, 3, 4)$ flavour ordering is given by \cite{Green:1987sp, Polchinski:1998rr}:
\begin{align} \label{eq-3-S4even}
    \mathcal{S}_+ \Big( p_{M}^{(i)}, \zeta_{M}^{(i)} \Big) &= F_{+}^{M_1 N_1 \cdots M_4 N_4} \Big( p_{M}^{(i)} \Big) \, \prod_{i=1}^{4} M_{M_i N_i}^{(i)} \nonumber \\
    &\propto \kappa_1 \alpha'^2 \, \frac{\Gamma(-\alpha' s) \, \Gamma(-\alpha' t)}{\Gamma(1 - \alpha' s - \alpha' t)} \, t^{M_1 N_1 \cdots M_4 N_4} \, \prod_{i=1}^{4} M_{M_i N_i}^{(i)},
\end{align}
where $s$ and $t$ are five-dimensional Mandelstam variables, $t^{\cdots}$ is built only from $\eta^{MN}$, and:
\begin{equation} \label{eq-3-M}
    M_{MN}^{(i)} = p_M^{(i)} \zeta_N^{(i)} - p_N^{(i)} \zeta_M^{(i)}.
\end{equation}
In $\widetilde{\mathcal S}_+$, $\widetilde{F}_{+}^{\cdots}$ and $\widetilde{M}_{MN}^{(i)}$ are to be interpreted as $F_{+}^{\cdots}$ and $M_{MN}^{(i)}$, subject to the following rules.
\begin{enumerate}[label=(\textbf{\roman*})]
    \item The five-dimensional Minkowski metric $\eta_{MN}$ is replaced by the AAdS$_5$ metric \eqref{eq-2-metric}.
    \item The momenta $p_{\mu}^{(i)}$ are replaced by the four-dimensional momenta $k_{\mu}^{(i)}$ of the mesons. In $\widetilde{F}_{+}^{\cdots}$, the components $p_{w}^{(i)}$ are neglected, whereas in $\widetilde{M}_{MN}^{(i)}$ they become $-i \nabla_{w}^{(i)}$, which act only on $\psi^{(i)}(w)$ and reduce to $-i \partial_{w}^{(i)}$ by antisymmetry.
    \item The polarisations and wavefunctions are replaced by those of the external mesons:
    \begin{equation} \label{eq-3-rule-polarisations}
        \zeta_{M}^{(i)} \psi^{(i)}(w) \to
        \begin{cases}
            \big( \zeta_{\mu}^{(i)} \psi_{n}(w), \, 0 \big) & \text{for vector and axial-vector mesons } B_\mu^{(n)}, \\
            \big( 0, 0, 0, 0, \, \phi_{0}(w) \big) & \text{for pseudoscalar mesons } \varphi^{(0)}, \\
            \big( 0, 0, 0, 0, \, \phi_{n}(w) \big) & \text{for would-be NG bosons } \varphi^{(n)} \text{ with } n \geq 1,
        \end{cases}
    \end{equation}
    with the wavefunctions $\psi_n(w)$ and $\phi_n(w)$ given by \eqref{eq-2-dcon} and \eqref{eq-2-dphi0}.
\end{enumerate}

For $|w_\ast| \sim \mathcal{O}(1)$, the momenta in the local inertial frame at $w$ are:\footnote{Hats refer to the orthonormal frame of the metric \eqref{eq-2-metric}, in which $V_{\hat\mu} = V_\mu/\sqrt{a(w)}$ and $V_{\hat w} = V_w/\sqrt{b(w)}$.}
\begin{equation} \label{eq-3-pscaling}
    p^{(i)}_{\hat\mu} = k^{(i)}_\mu / \sqrt{a(w)} \sim 1/\sqrt{\alpha'}, \qquad
    p^{(i)}_{\hat w} \sim \mathcal{O} \big( \nabla^{(i)}_w \big)/ \sqrt{b(w)} \sim 1/R_5.
\end{equation}
In general, the components $p_w^{(i)}$ thus appear to be subleading in $\sqrt{\alpha'}/R_5$. In $\smash{\widetilde{M}^{(i)}_{MN}}$, however, they cannot be neglected for longitudinally polarised mesons. For these, the leading part of the polarisation at large $s$, ${\zeta^{(i)}_\mu \approx k^{(i)}_\mu / m_n}$, drops out of $\widetilde{M}^{(i)}_{\mu\nu}$ by four-dimensional gauge invariance, and the leading contribution is ${\widetilde{M}^{(i)}_{\mu w} \, \psi_n(w) \approx i k^{(i)}_\mu \phi_n(w)}$, where we used \eqref{eq-2-dcon}. It is of zeroth order in $\sqrt{\alpha'}/R_5$ and agrees, up to a phase, with that of the would-be NG boson $\varphi^{(n)}$, as expected from the NG boson equivalence theorem. Processes with only longitudinal mesons and pseudoscalars therefore scale as ${\mathcal{A}_{+} \sim s^{-2}}$ \cite{Armoni:2024gqv}, in agreement with the constituent counting rule.

In $\widetilde{F}_{+}^{\cdots}$, we expect $p_{w}^{(i)}$ to be negligible at leading order in $\sqrt{\alpha'}/R_5$, since it enters only via the five-dimensional Mandelstam variables. Without it, however, $\mathcal{A}_{+}$ has branch cuts in $s$ where simple poles are expected at tree level \cite{Armoni:2025dfq, Pyszkowski:2026ojl} (see also \cite{Bianchi:2021sug}), and our ansatz in \hyperref[sec-3-2]{Section 3.2} has the same cuts. As such, the sense in which this approximation holds requires further study. We carry out such a study in a toy model in \hyperref[appex-A]{Appendix A} and comment on its broader implications in \hyperref[sec-5]{Section 5}.


\subsection{An Ansatz for Odd-Intrinsic-Parity Meson Scattering} \label{sec-3-2}

In this subsection, we present our ansatz for high-energy fixed-angle meson scattering in the odd-intrinsic-parity sector of the model from \hyperref[sec-2]{Section 2}. Motivated by the Polchinski--Strassler proposal \cite{Polchinski:2001tt} and its generalisation \cite{Armoni:2024gqv}, we assume that the tree-level flavour-ordered four-point amplitude of our $\mathrm{U}(N_f)$ mesons in this sector takes the form:
\begin{equation} \label{eq-3-ansatz}
    \mathcal{A}_{-} \Big( k_{\mu}^{(i)}, \zeta_{\mu}^{(i)} \Big) = \int dw \sqrt{-g} \times \widetilde{\mathcal S}_{-} \Big( p_{M}^{(i)}, \zeta_{M}^{(i)} \Big) \times \prod_{i=1}^{4} \psi^{(i)}(w),
\end{equation}
where $\widetilde{\mathcal S}_{-}$ is a differential operator constructed from a five-dimensional Minkowski-space amplitude $\mathcal{S}_{-}$ of four massless gauge bosons, as we describe below.

Unlike in the even-intrinsic-parity sector described in \hyperref[sec-3-1]{Section 3.1}, where the tree-level Minkowski-space four-point open-superstring amplitude is a natural candidate for $\mathcal{S}_{+}$, there appears to be no analogous candidate for $\mathcal{S}_{-}$ without turning on background fields \cite{Green:1987sp, Polchinski:1998rr}. In the odd-intrinsic-parity sector, we instead propose the following ansatz for the $(1, 2, 3, 4)$ flavour-ordered amplitude:
\begin{equation} \label{eq-S4odd}
    \mathcal{S}_{-} \Big( p_{M}^{(i)}, \zeta_{M}^{(i)} \Big) = F_{-}^{M_1 N_1 \cdots M_4 N_4} \Big( p_M^{(i)} \Big) \, \prod_{i=1}^{4} M_{M_i N_i}^{(i)},
\end{equation}
where the rank-8 tensor $F_{-}^{\cdots}$ is given by:
\begin{equation}\label{eq-3-Fodd}
    F_{-}^{M_1 N_1 \cdots M_4 N_4} \propto \kappa_{2} {\alpha'}^{2} \, \frac{\Gamma(-\alpha' s) \, \Gamma(-\alpha' t)}{\Gamma(1 - \alpha' s - \alpha' t)}
    \biggg[
    \begin{aligned}
        &\epsilon^{M_3 M_1 N_1 M_2 N_2} \, \eta^{N_3 M_4} \, \eta^{N_4 Q} \, p_{Q}^{(2)} \\
        &+ \epsilon^{M_1 M_3 N_3 M_4 N_4} \, \eta^{N_1 M_2} \, \eta^{N_2 Q} \, p_{Q}^{(4)}
    \end{aligned}
    \biggg],
\end{equation}
and $M_{M N}^{(i)}$ is defined in \eqref{eq-3-M}. Notice that $F_{-}^{\cdots}$ contains explicit factors of $p_{M}^{(i)}$ with free indices, whereas the even-intrinsic-parity tensor $F_{+}^{\cdots}$ of \eqref{eq-3-S4even} does not.\footnote{This is special to four-point scattering. For $n>4$, such factors can appear in the even-intrinsic-parity $n$-point amplitudes of both $\mathrm{U}(1)$ and $\mathrm{U}(N_f)$ gauge bosons, although the explicit proposal of \cite{Armoni:2024gqv} covers only the former.} Such momentum factors are generic to the odd-intrinsic-parity sector. This is because each $\epsilon^{\cdots}$ symbol carries five indices and each metric tensor $\eta^{MN}$ two, so that a tensor of even rank with an odd number of $\epsilon^{\cdots}$ symbols must also contain an odd number of momentum factors.

This sector is also restricted by the $\mathrm{U}(N_f)_V$ flavour symmetry and charge conjugation. For gauge bosons with indices $a_i$, the full amplitude $\mathcal{S}_{-}^{a_1 \cdots a_4}$ is the sum of $\mathcal{S}_{-}$ over the six cyclically inequivalent orderings $\sigma$ of its legs, each multiplied by its flavour trace. Since $\mathcal{S}_{-}$ is odd under leg reversal by charge conjugation \eqref{eq-2-C}, the orderings pair up as follows:
\begin{equation} \label{eq-3-full}
    \mathcal{S}_{-}^{a_1 \cdots a_4} = \frac{1}{2} \sum_{\sigma \in S_4 / \mathbb{Z}_4} \Big[ \operatorname{tr} \big( T^{a_{\sigma_1}} T^{a_{\sigma_2}} T^{a_{\sigma_3}} T^{a_{\sigma_4}} \big) - \operatorname{tr} \big( T^{a_{\sigma_4}} T^{a_{\sigma_3}} T^{a_{\sigma_2}} T^{a_{\sigma_1}} \big) \Big] \, \mathcal{S}_{-}(\sigma).
\end{equation}
For $N_f = 2$, the traces differ only if exactly one of their four generators is the isoscalar $T^{0}$. The allowed processes therefore involve exactly one isoscalar meson, such as the $\omega$-meson, in agreement with isospin and $G$-parity.

In the low-energy limit $\alpha' s, \alpha' t \to 0$, the amplitude $\mathcal{S}_{-}$ should match the field-theory amplitude $\mathcal{S}_{-}^{\mathrm{FT}}$, computed in \hyperref[appex-B]{Appendix B} from the YM--CS theory in five-dimensional Minkowski space. Our ansatz \eqref{eq-S4odd} has this property, since it can be written as:
\begin{equation} \label{eq-3-dress}
    \mathcal{S}_{-} = \frac{\Gamma(1 - \alpha' s) \, \Gamma(1 - \alpha' t)}{\Gamma(1 - \alpha' s - \alpha' t)} \, \mathcal{S}_{-}^{\mathrm{FT}}.
\end{equation}
The prefactor above is the familiar one that relates the open-superstring amplitude $\mathcal{S}_{+}$ to its low-energy YM counterpart \cite{Green:1987sp, Polchinski:1998rr}, and tends to one in this limit. For $\mathcal{S}_{-}$, in contrast, it is part of our ansatz and is fixed only in the low-energy limit. At the massive levels, which are the ones relevant to us, it can be modified by terms that vanish at low energies, such as the satellite terms of dual resonance models \cite{Mandelstam:1968czc, Matsuda:1969cso, Gross:1969db}:
\begin{equation} \label{eq-3-satellites}
    {\alpha'}^{2} s t \, \frac{\Gamma(m - \alpha' s) \, \Gamma(n - \alpha' t)}{\Gamma(m + n - \alpha' s - \alpha' t)}, \quad \text{with} \quad m, n \geq 1.
\end{equation}

It would be useful to determine how far consistency conditions fix the amplitude \eqref{eq-S4odd}, as in the amplitudes bootstrap programme \cite{Cheung:2024uhn}. We do not attempt this here, although we note that unitarity is less restrictive for $\mathcal{S}_{-}$ than for $\mathcal{S}_{+}$. Since $\mathcal{S}_{-}$ is linear in $\kappa_{2}$, its residues factorise into one even- and one odd-intrinsic-parity coupling. The poles of $\mathcal{S}_{-}$ must then also be poles of $\mathcal{S}_{+}$, as is the case for \eqref{eq-S4odd} and \eqref{eq-3-satellites}. The residues, however, have no definite sign and escape the positivity bounds that exclude the simplest factorisable satellite terms from four-point string amplitudes \cite{Basile:2026gnd}. In our view, \eqref{eq-S4odd} is still a useful first approach because of its simplicity. More importantly, we reproduce it by a worldsheet calculation in \hyperref[sec-4]{Section 4}. This shows that string theory can produce such an amplitude.

We now state our ansatz \eqref{eq-3-ansatz} explicitly:
\begin{equation} \label{eq-3-2-ansatz-detail}
    \mathcal{A}_{-} \Big( k_{\mu}^{(i)}, \zeta_{\mu}^{(i)} \Big) = \int dw \sqrt{-g} \, \times \widetilde{F}_{-}^{M_1 N_1 \cdots M_4 N_4} \Big( p_{\mu}^{(i)} \Big) \times \prod_{i=1}^{4} \widetilde{M}_{M_i N_i}^{(i)} \psi^{(i)}(w),
\end{equation}
where $\widetilde{F}_{-}^{\cdots}$ and $\widetilde{M}_{MN}^{(i)}$ follow from $F_{-}^{\cdots}$ and $M_{MN}^{(i)}$ by rules (\textbf{i})--(\textbf{iii}) of \hyperref[sec-3-1]{Section~3.1}, with $\epsilon^{\cdots}$ replaced by the tensor $\epsilon^{\cdots}/\sqrt{-g}$. We also drop the radial momenta $p_{w}^{(i)}$ in the~momentum factors of $\widetilde{F}_{-}^{\cdots}$, where they give terms of relative order $\sqrt{\alpha'}/R_{5}$. For transversely polarised mesons, the factors $\widetilde{M}_{\mu w}^{(i)}$ are of the same relative order, and we drop them as well whenever they compete with these terms. As a result, our ansatz makes no prediction for amplitudes to which these terms contribute at leading order, as we discuss in \hyperref[sec-3-3]{Section 3.3}.

The radial momenta in $\widetilde{F}_{-}^{\cdots}$ are dropped because $\mathcal{S}_{-}$ alone does not fix the amplitude at relative order $\sqrt{\alpha'}/R_{5}$. For example, momentum conservation in Minkowski space lets us replace $p^{(4)}_{w}$ in \eqref{eq-3-Fodd} by $-\sum_{i=1}^{3} p^{(i)}_{w}$, which leaves $\mathcal{S}_{-}$ unchanged. In the background \eqref{eq-2-metric}, however, the two forms differ by a term proportional to $\sum_{i=1}^{4} p^{(i)}_{w}$, which does not vanish, since the background is not invariant under radial translations. A proposal based on $\mathcal{S}_{-}$ is thus ambiguous at this order. The correct prescription should follow from a worldsheet calculation in this background, which we do not attempt here.

The amplitudes obtained from \eqref{eq-3-2-ansatz-detail} also have branch cuts in $s$. To show this explicitly, we consider $\pi^{a_1} \pi^{a_2} \to \pi^{a_3} \omega$ for $N_f = 2$, where $a_i$ are pion isospin indices and the~$\omega$-meson is transversely polarised. By \eqref{eq-3-rule-polarisations}, only $\widetilde{M}^{(i)}_{\mu w} \psi^{(i)}(w) = k^{(i)}_\mu \psi_\pi(w)$ is non-zero for the pions. For the~$\omega$-meson, only $\widetilde{M}^{(4)}_{\mu\nu}$ contributes, since $\zeta^{(4)}_w = 0$ and $p_w^{(4)}$ in $\widetilde{M}^{(4)}_{\mu w}$ would drop out here even if it were kept. Summing \eqref{eq-3-2-ansatz-detail} over the flavour orderings as in \eqref{eq-3-full}, we obtain:
\begin{equation} \label{eq-3-2-Aeg}
\begin{aligned}
    &\mathcal{A}^{a_1 a_2 a_3}_{\pi\pi\to\pi\omega} \Big( k^{(i)}_\mu, \zeta^{(4)}_\mu \Big) = -\frac{3 i \kappa_2 \alpha'}{2} \, \epsilon^{a_1 a_2 a_3} \, \epsilon^{\mu\nu\rho\sigma} \, \zeta^{(4)}_\mu k^{(1)}_\nu k^{(2)}_\rho k^{(3)}_\sigma \\
    &\qquad \times \int \frac{dw}{b(w)} \, \Big[ B(-\alpha'\tilde{s}, -\alpha'\tilde{t}) + B(-\alpha'\tilde{t}, -\alpha'\tilde{u}) + B(-\alpha'\tilde{u}, -\alpha'\tilde{s}) \Big] \, \psi_\pi(w)^3 \, \psi_\omega(w),
\end{aligned}
\end{equation}
where $\epsilon^{123} = 1$, $B$ is the Euler Beta function, and we neglect the mass of the~$\omega$-meson. The~sum of Beta functions has the form of Veneziano's original amplitude for this process with unit intercept~\cite{Veneziano:1968yb}, evaluated at the local Mandelstam variables. It is then integrated over $w$, weighted by the meson wavefunctions, as in the Polchinski--Strassler proposal \cite{Polchinski:2001tt}. Since we neglect $p_w^{(i)}$ in these variables, we have $\tilde{s} = s/a(w)$, so that at large enough real $s$, the integrand has poles in $w$ where $\alpha' \tilde{s}$ is a positive integer. As we show below, integrating over $w$ turns these poles into branch cuts in $s$, whereas the physical tree-level amplitude should have only simple poles in $s$, at the squared meson masses.

In the $s$-channel, where $t, u < 0$, only the first and third Beta functions have poles in~$\tilde{s}$, at $\alpha' \tilde{s} = n$ for integer $n \geq 0$. The $n = 0$ pole lies at $s = 0$ for every $w$ and thus remains a simple pole (from the exchange of vector mesons, whose masses we neglect). For $n \geq 1$, the position of the pole instead depends on $w$. To notice the branch cut, it suffices to take $n = 1$, for which the two pole terms add up to $a(w)/\big(a(w) - \alpha' s\big)$ at any scattering angle. Restoring the $i\epsilon$ prescription $s \to s + i\epsilon$ with $\epsilon \to 0^+$ and integrating over $w$ as in \eqref{eq-3-2-Aeg}, we obtain a real principal value and the imaginary part:
\begin{equation} \label{eq-3.2-Hs}
    \lim_{\epsilon \to 0^+} \mathrm{Im} \int \frac{dw}{b(w)} \, \frac{a(w) \, \psi_\pi(w)^3 \psi_\omega(w)}{a(w) - \alpha' (s + i\epsilon)} = \pi \, \Theta(s - s_0) \sum_j \frac{a(w_j) \, \psi_\pi(w_j)^3 \psi_\omega(w_j)}{b(w_j) \, \big| \partial_w a(w_j) \big|},
\end{equation}
where $\Theta$ is the Heaviside step function, $s_0 \coloneqq \min_w a(w)/\alpha'$, and the $w_j$ solve $a(w_j) = \alpha' s$ with $\partial_w a(w_j) \neq 0$ (two solutions for $s > s_0$ if $a(w)$ increases with $|w|$). Since $a(w)$ and $b(w)$ are positive, and $\psi_\pi(w)$ and $\psi_\omega(w) = \psi_1(w)$ have no zeros, all terms have the same sign. Hence, \eqref{eq-3.2-Hs} is non-zero for all $s > s_0$ in any background \eqref{eq-2-metric}. For $s_0 < s < 2 s_0$, no other level contributes, so that the~amplitude has a branch cut starting at $s_0 > 0$. At generic angles, others start at $n s_0$ for all $n \geq 2$. In the context of the Polchinski--Strassler proposal, such cuts were already noted in \cite{Andreev:2004sy} and also studied further in \cite{Bianchi:2021sug}.

As in the even-intrinsic-parity sector~\cite{Armoni:2025dfq, Pyszkowski:2026ojl} (see also \hyperref[sec-3-1]{Section~3.1}), we find branch cuts in~$s$ after completely neglecting $p_w^{(i)}$ in $\widetilde{F}_{-}^{\cdots}$. Since the physical tree-level amplitude should have only simple poles, it is not immediately clear in what sense this approximation holds. In~\hyperref[appex-A]{Appendix~A}, to better understand this we apply the Polchinski--Strassler proposal to a scattering amplitude in a simple field-theory model. We find that the issue is tied to both the limit $\epsilon \to 0^+$ and the analogue of $\alpha'/R_5^2 \to 0$, which do not commute pointwise in~$s$ above the branch point, but only in the sense of distributions. We also discuss further subtleties of the proposal there.

\subsection{Results from Power Counting and the Ansatz} \label{sec-3-3}

In this subsection, we give a general argument for the $s$-scaling of scattering amplitudes of the form \eqref{eq-3-2-ansatz-detail} with $\widetilde{F}_-^{\cdots}$ left unspecified. We show that, provided the leading contribution is non-vanishing, the scaling is insensitive to the details of our ansatz, including the addition of satellite terms of the form~\eqref{eq-3-satellites}. We then examine when the leading contribution vanishes for our particular ansatz and compare our results with the generalised constituent counting rule of pQCD~\cite{Ji:2003fw}. Finally, we discuss which of our scaling predictions may be affected by corrections in $\sqrt{\alpha'}/R_5$.

We first obtain the $s$-scaling in the high-energy fixed-angle regime from a general power counting argument that does not require our explicit ansatz \eqref{eq-3-2-ansatz-detail} as input. Assuming a holographic description of 2-to-2 odd-intrinsic-parity scattering processes following Polchinski--Strassler is possible, we expect our amplitudes to have the following general form:
\begin{equation} \label{eq-3-3-schematic}
    \mathcal{A}_{-} \Big( k_{\mu}^{(i)}, \zeta_{\mu}^{(i)} \Big) \sim \int dw \sqrt{-g} \times \widetilde{F}_{-}^{M_1 N_1 \cdots M_4 N_4} \Big( p_{\mu}^{(i)} , p_{w}^{(i)} \Big) \times \prod_{i=1}^{4} \widetilde{M}_{M_i N_i}^{(i)} \psi^{(i)}(w),
\end{equation}
where $\widetilde{F}_{-}^{\cdots}$ is a linear combination of tensors constructed from the metric, the momenta, and $\epsilon^{\cdots}/\sqrt{-g}$, and the $\widetilde{M}_{MN}^{(i)}$ act on the wavefunctions $\psi^{(i)}(w)$ as described in \hyperref[sec-3-1]{Section~3.1}. Notice that while previously we have dropped the $p_w$ component in $\widetilde{F}_-^{M_1N_1 \dots M_4 N_4}$, we include it here since it does not affect the $s$-scaling unless there is some symmetry making the amplitude vanish. We allow $\widetilde F_-$ to differ from \eqref{eq-3-Fodd} in explicit form, but still
require strong suppression for $|w_\ast|\ll 1$ and assume
that ${|w_\ast| \sim \mathcal{O}(1)}$ dominates the integral (since the
wavefunctions fall off for $|w_\ast|\gg 1$). 

To compute the $s$-scaling following a general power counting argument, it is useful to work with the rescaled variable $w_{\ast} = w/(R_5 \sqrt{\alpha^\prime s})$  as it becomes $\mathcal{O}(1)$ around the region the integral dominates. As we will see below, the $s$-dependence then comes only from the polarisations, the wavefunctions, and~the integration measure. To proceed with this argument, we use local inertial frame coordinates, and find in the UV-region that:
\begin{equation}
    \widetilde{F}_{-}^{M_1 N_1 \cdots M_4 N_4} \sim |w|^{n_w - n_4} \, \widetilde{F}_{-}^{\hat{M}_1 \hat{N}_1 \cdots \hat{M}_4 \hat{N}_4}, \qquad
    \prod_{i=1}^{4} \widetilde{M}_{M_i N_i}^{(i)} \sim |w|^{n_4 - n_w} \prod_{i=1}^{4} \widetilde{M}_{\hat{M}_i \hat{N}_i}^{(i)},
\end{equation}
where $n_w$ and $n_4$ are the numbers of $w$-indices and four-dimensional indices, respectively. 
$\widetilde{F}_{-}^{\hat{M}_1 \hat{N}_1 \dots \hat{M}_4 \hat{N}_4}$ depends only on the momenta $p_{\hat{\mu}}^{(i)}$ and $p_{\hat{w}}$, which are independent of $s$ in the dominant region as we pointed out earlier in \eqref{eq-3-pscaling}.
Hence, the powers of $|w|$ will only be in the polarisations, the wavefunctions, and~the integration measure as claimed. 

Let $n_T$, $n_L$, and $n_P$ be the numbers of external transverse mesons, longitudinal mesons, and pseudoscalars, respectively. The polarisations act on the wavefunctions as in \eqref{eq-3-rule-polarisations}, with~${\zeta_{\mu}^{(i)} \sim \mathcal{O}(1)}$ for transverse mesons and $\zeta_{\mu}^{(i)} \approx k_{\mu}^{(i)}/m_n$ for longitudinal ones. In the local inertial frame, the polarisations thus scale as $s^{-1/2}$ for transverse mesons, as~$s^{0}$ for longitudinal mesons, and as $s^{1/2}$ for pseudoscalars. Then after performing the rescaling $w_{\ast} = w/(R_5 \sqrt{\alpha^\prime s})$, the contraction of $\widetilde{F}_{-}^{\cdots}$ with the $\widetilde{M}_{MN}^{(i)}$ then scales as $s^{(n_P - n_T)/2}$, the wavefunctions \eqref{eq-2-pion} and \eqref{eq-2-vector} as $s^{-n_T - n_L - 3 n_P/2}$, and the integration measure as $s^2$. Using $n_T + n_L + n_{P} = 4$, we find that the leading scaling of the amplitude is:
\begin{equation} \label{eq-scaling}
    \mathcal{A}_{-} \sim s^{2 - \frac{3}{2} n_T - n_L - n_P} = s^{-2 - \frac{1}{2} n_T},
\end{equation}
unless there is a mechanism that suppresses this leading scaling. The scaling depends only on $n_T$, and is thus unchanged if a longitudinal meson is replaced by a pseudoscalar or vice versa. 

The argument above gives the naive $s$-scaling of our ansatz before accounting for symmetries in our amplitude. For example, the case $n_T = 0$ vanishes because the odd-intrinsic-parity amplitude is proportional to an odd number of Levi-Civita symbols $\epsilon^{\mu\nu\sigma\rho}$. When there are no transverse mesons, this symbol can only be contracted with the momenta.
One then needs 4 independent four-dimensional momenta for the amplitude to be nonzero, but this is not possible due to momentum conservation. Said in a different way, reflection across the plane of scattering is a symmetry of this process. 

We now compare \eqref{eq-scaling} with the generalised constituent counting rule \cite{Ji:2003fw}. The rule states that for pQCD, the amplitude in the high energy fixed angle regime decays like
\begin{equation} \label{eq-ccr}
    \mathcal{A} \sim s^{2 - \frac{1}{2}\sum_i (n_i + |l_{z,i}|)}\,,
\end{equation}
where $n_i$ is the minimal number of constituent partons in the $i$-th meson and $l_{z,i}$ is their total orbital angular momentum along its direction of motion. More explicitly, $l_{z,i}=\Lambda_i-\sum_{a=1}^{n_i}h_{i,a}$, where $\Lambda_i$ is the meson helicity and $h_{i,a}$ is the helicity of its $a$-th constituent. 

We have $\Lambda_i = \pm 1$ for transverse mesons and $\Lambda_i = 0$ for~longitudinal mesons and pseudoscalars. As with the momenta, we treat all helicities and angular momenta as incoming, so that an outgoing meson with helicity $+1$ has $\Lambda_i = -1$. Here, we focus on hard scattering  which preserves quark helicities (that is, $\sum_{i, a} h_{i,a} = 0$) \cite{Brodsky:81}.  Thus, we obtain:
\begin{equation}
    \sum_i |l_{z,i}| \geq \Big| \sum_i l_{z,i} \Big| = \Big| \sum_i \Lambda_i \Big|.
\end{equation}
Setting $n_i=2$ in \eqref{eq-ccr}, the leading scaling of a meson scattering process in pQCD is thus bounded by:
\begin{equation}
    s^{2 - \frac{1}{2} \sum_i n_i - \frac{1}{2} |\sum_i \Lambda_i|} = s^{-2 - \frac{1}{2} |\sum_i \Lambda_i|}.
\end{equation}
We expect that in the odd-intrinsic-parity sector this bound can be realised when $n_T \neq 0$. Since the minimum of $|\sum_i \Lambda_i|$ is $n_T \bmod 2$, this gives at most $s^{-2}$ for even $n_T$ and $s^{-5/2}$ for odd $n_T$. Comparing with \eqref{eq-scaling}, our ansatz agrees with the counting rule when $n_T = 0, 1$, while for $n_T = 2,3,4$ it does not agree. However, as we soon explain this disagreement requires additional care. The full comparison is given in Table~\ref{table-comparison}, with an example for each $n_T$ that respects flavour symmetry and charge conjugation.

\begin{table}[!t]
\centering
\renewcommand{\arraystretch}{1.25}
\setlength{\tabcolsep}{10pt}
\begin{tabular}{@{}c l c c c@{}}
\toprule
$n_T$ & Example & \renewcommand{\arraystretch}{1}\begin{tabular}{@{}c@{}}Generalised\\ Constituent Counting Rule\end{tabular} & Ansatz & Predictive? \\
\midrule
0 & $\pi \pi \to \pi \omega_L$ & \multicolumn{2}{c}{\hspace*{48pt}vanishes by parity} & --- \\
1 & $\pi \pi \to \pi \omega_T$ & $s^{-5/2}$ & $s^{-5/2}$ & yes \\
2 & $\pi \rho_T \to \rho_L\, \omega_T$ & $s^{-2}$ & $s^{-3}$ & no \\
3 & $\rho_T \rho_T \to \pi \omega_T$ & $s^{-5/2}$ & $s^{-7/2}$ & depends on $\sum_i \Lambda_i$ \\
4 & $\rho_T \rho_T \to \omega_T\, a_{1T}$ & $s^{-2}$ & $s^{-4}$ &  no${}^{\ast}$ \\
\bottomrule
\end{tabular}
\caption{High-energy fixed-angle scaling for $n_T$ transversely polarised mesons. The ansatz is predictive when it is of lower order in $\sqrt{\alpha'}/R_5$ than the terms with $p_w \neq 0$ in $\widetilde{F}_-$. The ${}^{\ast}$ in the final row is there to note that the $n_T = 4$ case is rendered non-predictive by possible effects beyond the scope of this paper (see the end of this section).}
\label{table-comparison}
\end{table}

To understand the discrepancy, we recall how one arrives at the generalised constituent counting rule. As explained in Appendix A of \cite{Armoni:2024gqv}, the original constituent counting rule follows from the leading $s$-scaling of tree-level QCD diagrams, where one assigns some power of $s$ to each external leg, propagator, and interaction vertex. This~derivation does not fully reproduce the generalised constituent counting rule, since it assigns a factor of~$\sqrt{s}$ to each meson, which does not need to hold in general. To understand how this rule gets modified, let us introduce the meson distribution function, which is schematically given by \cite{Ball:1996tb, Ball:1998sk, Diehl:1998pd, Anikin:2009bf}:
\begin{equation} \label{eq-3-3-DA}
    \bra{\Psi} q \bar{q} \ket{0} = f \Big( \sqrt{s} \, \Gamma^{(2)} \Phi^{(2)} + m \, \Gamma^{(3)} \Phi^{(3)} + \cdots \Big).
\end{equation}
Here $\ket{\Psi}$ is the state of a meson with energy of order $\sqrt{s}$, $f$ is the decay constant of the meson and $m$ is a hadronic mass scale such as the meson mass. The superscripts on $\Gamma^{\cdots}$ denote the twist. $\Gamma^{(2)}$ and $\Gamma^{(3)}$ are products of gamma matrices that depend on the meson species, and $\Phi^{(2)}$ and $\Phi^{(3)}$ are nonperturbative distribution functions. The rule of assigning $\sqrt{s}$ to each meson only holds if the twist-2 term contributes. If this term vanishes in a process, the twist-3 term becomes leading. Since it is suppressed by $1/\sqrt{s}$ in comparison, one arrives at the generalised rule \eqref{eq-ccr}. In terms of the angular momentum, the twist-2 term has $l_z = 0$ and the twist-3 term has $l_z = \pm 1$ \cite{Ji:2003yj, Goloskokov:2013mba}.

Here we state an example of a missing operator in our model.
For a transverse meson, the twist-2 contribution comes from the tensor operator $\bar{q}\Gamma^{(2)}q = \bar{q} [\gamma^\mu, \gamma^\nu] q$, which has no counterpart in our holographic model.\footnote{In the bottom-up hard-wall models of \cite{Cappiello:2010tu,Domokos:2011dn,Alvares:2011wb}, the counterpart of the tensor operator is a bulk two-form field, see~\hyperref[sec-5]{Section~5} for more discussion} If one ignores this contribution, one can see that the generalised constituent counting rule reproduces the scaling laws of our ansatz. One can take each transverse meson to have $|l_{z,i}| = 1$ and the remaining mesons to have $l_{z,i} = 0$, so that the counting rule \eqref{eq-ccr} gives the same answer as holographic QCD \eqref{eq-scaling}.\footnote{Here we do not claim exact correspondence when one ignores the twist-2 component of transverse mesons. In particular, in pQCD, a process with $n_T = 1$ can achieve $s^{-5/2}$ scaling if the transverse meson is in a twist-2 state and one other non-transverse meson is in a twist-3 state.}

Finally, the power counting in \eqref{eq-scaling} requires some additional care for processes whose leading contribution in the $\sqrt{\alpha'}/R_5$ expansion vanishes. For such processes, terms subleading in $\sqrt{\alpha'}/R_5$ may still contribute at the leading power of $s$. Restoring $\alpha'$ and $R_5$, we find that $\widetilde{M}_{\hat{\mu} \hat{w}}^{(i)}$ of a transverse meson is suppressed by $\sqrt{\alpha'}/R_5$ relative to $\widetilde{M}_{\hat{\mu} \hat{\nu}}^{(i)}$ in the dominant region.  Recall from \eqref{eq-3-pscaling} that  $p_{\hat{w}}$ is suppressed by a factor $\sqrt{\alpha^\prime}/R_5$. Therefore, our ansatz becomes incomplete if terms with $\widetilde{F}^{\dots}_-(p_w = 0)$ have the same order of $\sqrt{\alpha^\prime}/R_5$ as terms with $\widetilde{F}^{\dots}_-(p_w \neq 0)$, as the latter is not well-defined in our ansatz. In order to see which case is incomplete, one compares the maximum number of external legs of the form $\widetilde{M}_{\hat{\mu }\hat{\nu}} \psi_{T}(w)$ such that the amplitude does not vanish for the $p_w = 0$ case and the $p_w \neq 0$ case. Here, $\psi_T(w)$ denotes the wavefunction of a transversely polarised meson. If the number is larger for the $p_w \neq 0$ case then our ansatz is incomplete. We find that this is the case for all helicity configurations of $n_T = 2$ processes, when $\sum_{i} \Lambda_i = \pm 3$ for $n_T=3$ processes, and when $\sum_{i} \Lambda_i = \pm 2$ for $n_T=4$ processes.

Assuming that a worldsheet description of our ansatz exists, well-defined stringy corrections arising from the variation of the background over distances of order $\sqrt{\alpha'}$ may contribute at the same order as the first non-vanishing terms in our calculation, which will render the $n_T=4$ case ambiguous. 
Subject to these caveats, the processes for which our ansatz gives a complete leading-order prediction are therefore those with $n_T=1$ and those with $n_T=3$ for $|\sum_i\Lambda_i|=1$ for which the amplitudes scale as $s^{-5/2}$ and $s^{-7/2}$, respectively. These results are summarised in Table~\ref{table-comparison}.


\section{A Superstring Amplitude in Minkowski Space with RR Flux} \label{sec-4}

In this section, we motivate the Minkowski-space amplitude $\mathcal{S}_{-}$ in \eqref{eq-S4odd}, on which our ansatz \eqref{eq-3-ansatz} is based, and show that it can be obtained from superstring theory. Recall that in \hyperref[sec-3-2]{Section 3.2}, we constructed $\mathcal{S}_{-}$ by dressing the field-theory amplitude $\mathcal{S}_{-}^{\mathrm{FT}}$ of \hyperref[appex-B]{Appendix B} with the Veneziano factor of tree-level open-superstring amplitudes. Since our model is bottom-up, our ansatz is not derived from a worldsheet theory. Despite this, it would be interesting to investigate whether such a theory exists. Concretely, such a theory should describe strings in an effectively AAdS$_5$ background, with the YM--CS theory \eqref{eq-2-action} as the low-energy effective theory of its flavour branes. In the high-energy fixed-angle regime, its even- and odd-intrinsic-parity amplitudes should then be given by \eqref{eq-3-genPS} and \eqref{eq-3-ansatz}, respectively, at leading order in $\sqrt{\alpha'}/R_5$.

If such a worldsheet theory exists, we expect that the argument of Polchinski and Strassler \cite{Polchinski:2001tt} would continue to suggest that the input of our ansatz should be a Minkowski-space amplitude.\footnote{See \cite{Brower:2006ea} for further motivation of the Polchinski--Strassler proposal.} By \eqref{eq-3-pscaling}, the~local inertial momenta $p^{(i)}_{\hat\mu}$ are of order $1/\sqrt{\alpha'}$ in the region that dominates the~integral over $w$, so that the scattering takes place over distances of order $\sqrt{\alpha'}$. The~background and the wavefunctions $\psi^{(i)}(w)$, in contrast, vary along $w$ over distances of order ${R_5 \gg \sqrt{\alpha'}}$. The scattering should therefore be local in the bulk, and we expect the worldsheet theory to reduce to that in Minkowski space near the scattering point. The meson amplitudes then follow from Minkowski-space amplitudes at the local inertial momenta, weighted by the wavefunctions and integrated over $w$, as in \eqref{eq-3-genPS} and \eqref{eq-3-ansatz}.

The~D4/D8 model realises an~effective action of the~same form as \eqref{eq-2-action}, with the~correct anomaly structure of QCD, although in a~different background, and we expect that it can serve as a~useful guide. In this model, the CS term arises from the Wess--Zumino coupling $\int F_4 \wedge \omega_5(A)$ of the \mbox{D8-branes}, with $F_4$ the RR flux through the $\mathrm{S}^4$ that they wrap~\cite{Sakai:2004cn}. The~CS term in \eqref{eq-2-action} could have a~similar origin in the~conjectured worldsheet theory discussed above, with $\kappa_2$ proportional to an~RR flux. In that case, $\mathcal{S}_{-}$, which is linear in $\kappa_2$, would arise at first order in this flux. The~ratio $\kappa_2 / (\kappa_1 \sqrt{\alpha'})$ would measure the~flux in string units, so that we would expect higher orders to be suppressed for our choice of $\kappa_1$ in \hyperref[sec-2]{Section~2}, for which this ratio is of order $\sqrt{\alpha'}/R_5$.

We thus consider coincident D8-branes along $x^0, \ldots, x^8$ and a~constant field strength $F_{5678}$. The~gauge bosons have momenta and polarisations along $x^0, \ldots, x^4$, which we identify with $x^M = (x^\mu, w)$, so that polarisations along $w$ correspond to pseudoscalars. To~first order in the~flux, their amplitude is given by the~disk correlator \eqref{eq:d8-gauge-fixed} of four open-string vertex operators on the~boundary and one RR vertex operator in the~interior. With~legs 1, 3 and 4 fixed at $0$, $1$ and $\infty$, the~$(1,2,3,4)$ ordering reads:
\begin{equation}
    \mathcal{S}_{\mathrm{D8}} \propto \int_0^1 dx \int_{\mathbb{H}} d^2z \, \Big\langle  cU_A^{(0)}(0) \, U_A^{(0)}(x) \, cU_A^{(0)}(1) V_A^{(-1)}(\infty) \, U_{C_3}^{(-1/2,-1/2)}(z, \bar z) \Big\rangle.
\end{equation}
The~key step is the~selection rule \eqref{eq:d8-trace}, by which the~spinor trace with $\mathcal{R}_{(4,8)}$ of \eqref{eq:d8-R-matrix} is non-zero only for five unpaired gamma matrices, where it is proportional to $F_{5678}\,\epsilon^{M_1 \cdots M_5}$. This is the~origin of the~Levi-Civita symbol, which is absent without the~flux. Only three types of terms \eqref{eq:d8-structures} remain. After performing the~integrals, we find to all orders in $\alpha'$:
\begin{equation} \label{eq-4-result}
    \mathcal{S}_{\mathrm{D8}} \propto \frac{\Gamma(1-\alpha's) \, \Gamma(1-\alpha't)}{\Gamma(1-\alpha's-\alpha't)} \, \mathrm{K}(1,2,3,4),
\end{equation}
where the~kinematic factor $\mathrm{K}$ is given in \eqref{eq:d8-K}.

We have checked that $\mathrm{K}$ is gauge invariant on all four legs and that its residues at $s=0$ and $t=0$ factorise into a~YM and a~CS three-point vertex. In fact, $\mathrm{K}$ is proportional to the~field-theory amplitude $\mathcal{S}_{-}^{\mathrm{FT}}$ of \hyperref[appex-B]{Appendix~B}, as expected from the~low-energy limit. More importantly, $\alpha'$ enters \eqref{eq-4-result} only through the~Veneziano factor of open-superstring amplitudes, as in the~even-intrinsic-parity sector~\cite{Armoni:2024gqv}. Thus, up to an~overall normalisation, \eqref{eq-4-result} reproduces the~amplitude $\mathcal{S}_{-}$ in \eqref{eq-3-dress}, with no satellite terms of the~form \eqref{eq-3-satellites}.


\section{Summary and Outlook} \label{sec-5}

In this paper, we proposed an ansatz for high-energy fixed-angle scattering of four mesons in the odd-intrinsic-parity sector of a bottom-up holographic QCD model. Motivated by the~Polchinski--Strassler proposal~\cite{Polchinski:2001tt} and its generalisation to mesons~\cite{Armoni:2024gqv}, we took as input a~Minkowski-space amplitude~$\mathcal{S}_{-}$, which we evaluated at the~local inertial momenta and integrated over~$w$, weighted by the~meson wavefunctions, as in~\eqref{eq-3-2-ansatz-detail}. We constructed $\mathcal{S}_{-}$ by dressing the field-theory amplitude $\mathcal{S}_{-}^{\mathrm{FT}}$ of five-dimensional YM--CS theory with the same open-superstring Veneziano factor as in the even-intrinsic-parity ansatz in \cite{Armoni:2024gqv}. For $\pi \pi \to \pi \omega$, this gives a holographic realisation of Veneziano's original amplitude with unit intercept \cite{Veneziano:1968yb}, which, unlike the four-tachyon amplitude of the bosonic string, has no tachyon poles.

The low-energy matching to $\mathcal{S}_{-}^{\mathrm{FT}}$, however, does not fix $\mathcal{S}_{-}$ uniquely and leaves room for additional contributions that vanish at low energies, such as the satellite terms \eqref{eq-3-satellites}. We expect that such terms may affect the angular dependence of our amplitudes. In \hyperref[sec-3-3]{Section~3.3}, we showed that the \mbox{$s$-scaling} is nevertheless insensitive to them in the high-energy fixed-angle regime, provided the coefficient of the leading power of $s$ does not vanish.

By power counting, our amplitudes with $n_T \geq 1$ transversely polarised mesons scale as~$s^{-2-n_T/2}$. At leading order in $\sqrt{\alpha'}/R_5$, our ansatz gives a prediction only for $n_T = 1$ and for some helicities at $n_T = 3$. Our amplitudes match the leading pQCD power for $n_T = 1$, as in $\pi \pi \to \pi \omega$ with a transverse \mbox{$\omega$-meson}, but can fall faster for $n_T \geq 2$. We attributed one reason for this mismatch to the tensor operator $\bar{q}[\gamma^\mu,\gamma^\nu]q$, which has no dual bulk field in our model. It~would be interesting to incorporate a bulk two-form field dual to this operator \cite{Cappiello:2010tu, Domokos:2011dn, Alvares:2011wb} into our ansatz.
In general, there are other operators without a counterpart in our model, and whenever only these can give the leading contribution, we expect that our ansatz also fails to account for it.

Motivated by the origin of the CS term in the D4/D8 model, we computed in \hyperref[sec-4]{Section~4} the disk amplitude of four gauge bosons on D8-branes in Minkowski space at first order in a constant RR four-form flux. It reproduces our input $\mathcal{S}_{-}$ with no satellite terms. Without this flux, the same setup gives the input of \cite{Armoni:2024gqv} for the even-intrinsic-parity sector. Although this calculation provides an explicit superstring realisation of $S_-$, the derivation of our ansatz \eqref{eq-3-2-ansatz-detail} and the uniqueness of $S_-$ remain open questions.

In \hyperref[appex-A]{Appendix A}, we examined in what sense the Polchinski--Strassler approximation holds in a field-theory toy model. We found that it completely neglects the radial momenta in the five-dimensional Mandelstam variables and thereby turns the simple poles of the exact amplitude into a branch cut (see also \cite{Andreev:2004sy, Bianchi:2021sug, Armoni:2025dfq, Pyszkowski:2026ojl}). Along this cut, we found that it holds in the sense of distributions in $s$, but not pointwise. At fixed real $s$ between the poles, the exact amplitude is real, whereas the approximation has a non-zero imaginary part. Its real part, the principal value, typically differs from the exact amplitude by an amount of the order of this imaginary part, and due to this the error in the approximation is not suppressed at typical values of $s$ by the analogue of $\alpha'/R_5^2$ in the toy model.

In the high-energy fixed-angle regime, we expect most of these results to carry over to our ansatz \eqref{eq-3-ansatz}. The approximation should hold away from the real axis in $s$ and, at real $s$, in the sense of distributions. The $s$-scaling of \hyperref[sec-3-3]{Section 3.3} and of \cite{Polchinski:2001tt, Bianchi:2021sug, Armoni:2024gqv} should then be understood in this sense. At real~$s$, however, the approximation should fail pointwise, since the imaginary part of our ansatz is in general non-zero along the branch cuts, while the physical amplitude is real between its poles at tree level. In the toy model, the error of the principal value at typical $s$ is of the order of the imaginary part of the approximation. It would be interesting to study whether this also holds for our ansatz and to apply such analysis the predictions for $\pi^+ \pi^- \to \pi^+ \pi^-$ based on the ansatz in \cite{Armoni:2024gqv}, where such an error would be important for the comparison of the principal value with experimental data in \cite{Armoni:2025dfq, Pyszkowski:2026ojl}.

Independently of holography, large-$N_c$ QCD has been studied with bootstrap methods, which constrain meson amplitudes through general principles such as crossing symmetry and~unitarity. This was first done for pions~\cite{Albert:2022oes, Fernandez:2022kzi, Albert:2023jtd, Albert:2023seb, Bocchia:2026kew} and more recently for the~lightest vector mesons~\cite{Albert:2026pkf, Albert:2026egu}. A~combined system of both would contain odd-intrinsic-parity processes such as~$\pi\pi \to \pi\omega$, for which our ansatz could serve as a~point of comparison in the~\mbox{high-energy} fixed-angle regime. It~also gives an~explicit angular dependence, which the~constituent counting rule does not provide. Since large-$N_c$ amplitudes have only simple poles in~$s$, such a~comparison should again be made after averaging over~$s$ at fixed angle rather than pointwise, similar to the~smearing suggested in~\cite{Bocchia:2026kew}. In~addition, although the~residues of~$\mathcal{S}_{-}$ have no definite sign by themselves, unitarity in the~combined system might restrict the~satellite terms~\eqref{eq-3-satellites}.


\acknowledgments{BP would like to thank R. A. Janik and S. Sugimoto for valuable discussions. The authors also acknowledge the use of Claude (Anthropic), ChatGPT (OpenAI), and Gemini (Google) throughout the work on this paper.

JB acknowledges support of the Department of Atomic Energy, Government of India, under project no. RTI4019. UN is grateful for the support from the Kyoto iUP Scholarship. JN acknowledges support from the core research grant from the Science and Engineering Research Board (now Anusandhan National
Research Foundation), Government of India,  under grant agreement number CRG/2023/007670.}

\clearpage


\appendix

\section{Poles, Branch Cuts, and the Polchinski--Strassler Proposal} \label{appex-A}

In this appendix, we revisit the Polchinski--Strassler approximation of \hyperref[sec-3-1]{Section~3.1} using a~simple toy model (see Section~3.3 of~\cite{Armoni:2024gqv}) to illustrate in what sense we expect it to hold at real Mandelstam~$s$. Recall that this approximation neglects the momentum components $p_w^{(i)}$ along~$w$ in~the five-dimensional Mandelstam variables, as they are argued to be suppressed by~$\sqrt{\alpha'}/R_5$. For our ansatz~\eqref{eq-3-ansatz}, however, it leads to branch cuts in~$s$ (see \hyperref[sec-3-2]{Section~3.2}, and \cite{Bianchi:2021sug, Armoni:2025dfq, Pyszkowski:2026ojl} for analogous results), whereas the physical tree-level amplitude should have only simple poles. It is therefore not immediately evident in what sense the~approximation becomes exact at real~$s$ as ${\alpha'/R_5^2 \to 0}$. To investigate this, we examine the approximation in the setting of the toy model.

This model describes the 2-to-2 scattering of pions through the~$s$-channel exchange of a~scalar field~$X$ of mass~$M$. Here, the~approximation neglects the~momentum of~$X$ along~$w$, and the~limit ${M^2 R_5^2 \to \infty}$ corresponds to ${\alpha'/R_5^2 \to 0}$ for our ansatz. We evaluate the~exact amplitude $\mathcal{A}_{\mathrm{KK}}$ (a~sum over Kaluza--Klein modes) and the~approximate one $\mathcal{A}_{\mathrm{PS}}$ (with~branch point~$s_0$) at ${s + i \epsilon}$. For real~fixed $s>s_0$, we find:

\begin{enumerate}[label=(\textbf{\alph*})]
    \item If ${M^2 R_5^2 \to \infty}$ at fixed ${\epsilon > 0}$, then $\mathcal{A}_{\mathrm{KK}}$ converges pointwise to~$\mathcal{A}_{\mathrm{PS}}$, see~\eqref{eq-A-limits}.
    \item If we take ${\epsilon \to 0^+}$ first, then $\mathcal{A}_{\mathrm{KK}}$ does not converge pointwise as ${M^2 R_5^2 \to \infty}$ for ${s > s_0}$, where its poles become dense. Between them, $\mathcal{A}_{\mathrm{KK}}$ is real, and at typical~$s$, its difference from ${\mathrm{Re} \, \mathcal{A}_{\mathrm{PS}}}$ remains of the~order of~${\mathrm{Im} \, \mathcal{A}_{\mathrm{PS}}}$, see \eqref{eq-A-typical} and~\eqref{eq-A-fraction}.
    \item If we take ${\epsilon \to 0^+}$ first, then $\mathcal{A}_{\mathrm{KK}}$ still converges to~$\mathcal{A}_{\mathrm{PS}}$ as ${M^2 R_5^2 \to \infty}$ once both are integrated against a~test function of~$s$, where the~imaginary part comes from the~poles of~$\mathcal{A}_{\mathrm{KK}}$, see~\eqref{eq-A-avg}.
\end{enumerate}

For real ${s > s_0}$, the~limits ${M^2 R_5^2 \to \infty}$ and ${\epsilon \to 0^+}$ therefore commute only in the~sense of distributions, not pointwise. As ${M^2 R_5^2 \to \infty}$, the~approximation thus becomes exact there only in this sense. We~expect the~same to hold for our ansatz~\eqref{eq-3-ansatz} as ${\alpha'/R_5^2 \to 0}$.

The toy model is specified by the following action in the~hard-wall background:
\begin{equation} \label{eq-toy-action}
\begin{split}
    S = \int d^{4}x \, dw \sqrt{-g} \bigg[ -\frac{1}{4} g^{MN} g^{PQ} F_{MP} F_{NQ} &- \frac{1}{2} g^{MN} \partial_{M} X \partial_{N} X \\
    &- \frac{1}{2} M^{2} X^{2} + \frac{\kappa}{4} X g^{MN} g^{PQ} F_{MP} F_{NQ} \bigg],
\end{split}
\end{equation}
where $A_M$ is an~abelian gauge field, $X$ is the~exchanged scalar field of mass~$M$, and $\kappa R_5^{-3/2}$ is a~small dimensionless coupling. Here, we have ${w \geq w_{\mathrm{IR}} > 0}$ and ${a(w) = 1/b(w) = w^2/R_5^2}$ in~\eqref{eq-2-metric}, so that ${\sqrt{-g} = w^3/R_5^3}$. Boundary conditions at ${w = w_{\mathrm{IR}}}$ replace the~smooth IR region of \hyperref[sec-2]{Section~2}. We impose ${A_{\mu}(w_{\mathrm{IR}}) = 0}$ and expand $A_M$ as in~\eqref{eq-2-KK}.\footnote{The condition ${A_{\mu}(w_{\mathrm{IR}}) = 0}$ retains only the analogues of those modes of $A_\mu$ in \hyperref[sec-2]{Section~2} that are odd under ${w \to -w}$, which describe axial-vector mesons.} This leaves a~gauge-invariant zero mode in~$A_w$, which plays the~role of the~pion. Its~wavefunction is ${\phi_0(w) = \sqrt{2} \, R_5^{3/2} w_{\mathrm{IR}} / w^3}$, normalised as in~\eqref{eq-2-ortho} with ${\kappa_1 = 1}$.

To proceed, we expand $X$ in canonically normalised Kaluza--Klein (KK) modes $\chi^{(n)}$:
\begin{equation} \label{eq-A-KK}
    X(x^\mu, w) = \sum_{n=1}^{\infty} \chi^{(n)}(x^\mu) \, \xi_n(w), \qquad
    \int dw \, \frac{\sqrt{-g}}{a(w)} \, \xi_n(w) \, \xi_m(w) = \delta_{nm}.
\end{equation}
Here, the radial wavefunctions $\xi_n(w)$ form a~complete set. They vanish as ${w \to \infty}$ and obey the~Neumann boundary condition ${\partial_w \xi_n(w_{\mathrm{IR}}) = 0}$. We further require:
\begin{equation} \label{eq-A-modes}
    \big[ \mathcal{D}(w) - M^2 \big] \, \xi_n(w) = - \frac{m_n^2}{a(w)} \, \xi_n(w), \qquad
    \mathcal{D}(w) \coloneqq \frac{1}{\sqrt{-g}} \, \partial_w \sqrt{-g} \, a(w) \, \partial_w,
\end{equation}
where $m_n$ now denotes the mass of $\chi^{(n)}$. We consider the tree-level $s$-channel contribution to 2-to-2 pion scattering mediated by $X$. The exact amplitude is a sum over the KK modes:
\begin{gather}
    \mathcal{A}_{\mathrm{KK}}(s + i \epsilon) = \mathrm{K}(s) \sum_{n=1}^{\infty} \frac{\kappa_n^2}{s + i \epsilon - m_n^2}, \qquad \epsilon > 0, \label{eq-A-exact} \\
    \mathcal{A}_{\mathrm{KK}}(s) \coloneqq \lim_{\epsilon \to 0^+} \mathcal{A}_{\mathrm{KK}}(s + i \epsilon) = \mathrm{K}(s) \sum_{n=1}^{\infty} \kappa_n^2 \, \bigg[ \mathrm{PV} \frac{1}{s - m_n^2} - i \pi \, \delta \big( s - m_n^2 \big) \bigg], \label{eq-A-exact-real}
\end{gather}
where $\mathrm{K}(s)$ is a real kinematic factor that we set to one from now on. The couplings $\kappa_n$ of $\chi^{(n)}$ to two pions and, by the completeness of $\xi_{n}(w)$, the sum of all residues are given by:
\begin{equation} \label{eq-A-sumrule}
    \kappa_n = \kappa \int dw \sqrt{-g} \, \xi_{n}(w) \, \phi_{0}^{2}(w), \qquad
    \sum_{n=1}^{\infty} \kappa_n^2 = \kappa^2 \int dw \sqrt{-g} \, a(w) \, \phi_{0}^{4}(w) = \frac{2 \kappa^2 R_5}{3 w_{\mathrm{IR}}^2}.
\end{equation}

Following \cite{Armoni:2024gqv, Pyszkowski:2026ojl}, we write \eqref{eq-A-exact} in terms of the five-dimensional propagator of $X$:
\begin{equation} \label{eq-A-prop}
    \mathcal{A}_{\mathrm{KK}}(s + i \epsilon) = \kappa^2 \int dw \sqrt{-g} \, \phi_{0}^{2}(w) \, \big[ \mathcal{R}_0^{-1}(w) + \mathcal{D}(w) \big]^{-1} \phi_{0}^{2}(w),
\end{equation}
where ${\mathcal{R}_0^{-1}(w) \coloneqq (s + i \epsilon) / a(w) - M^2}$. The~inverse of ${\mathcal{R}_0^{-1}(w) + \mathcal{D}(w)}$ is defined with the~boundary conditions of $\xi_n(w)$. By~\eqref{eq-A-modes}, expanding the~second $\phi_0^2(w)$ in ${\xi_n(w) / a(w)}$ gives~\eqref{eq-A-exact}. Without keeping track of~$i \epsilon$, it was argued in \cite{Armoni:2024gqv} that $\mathcal{D}(w)$ can be neglected for ${M^2 R_5^2 \gg 1}$. As we discuss below, this requires care for modes with ${m_n^2 \approx s}$, on which $\mathcal{D}(w)$ nearly cancels $\mathcal{R}_0^{-1}(w)$. Neglecting $\mathcal{D}(w)$ gives the Polchinski--Strassler approximation:
\begin{equation} \label{eq-A-APS}
    \mathcal{A}_{\mathrm{PS}}(s + i \epsilon) = \kappa^2 \int dw \sqrt{-g} \, \mathcal{R}_{0}(w) \, \phi_{0}^{4}(w).
\end{equation}
As ${\epsilon \to 0^+}$, the~real part of this integral becomes its principal value (PV), and we find:
\begin{equation} \label{eq-A-cut}
    \mathcal{A}_{\mathrm{PS}}(s) = \frac{2 \kappa^2 R_5}{w_{\mathrm{IR}}^2 s} \Bigg[ \frac{1}{3} + \frac{s_0}{2 s} + \frac{s_0^2}{s^2} + \frac{s_0^3}{s^3} \bigg( \ln \Big| \frac{s}{s_0} - 1 \Big| - i \pi \, \Theta(s - s_0) \bigg) \Bigg],
\end{equation}
where ${s_0 = M^2 a(w_{\mathrm{IR}})}$ is the branch point and $\Theta$ is the Heaviside step function. In place of the~simple poles of~\eqref{eq-A-exact}, we thus find a~branch cut along ${s > s_0}$, similar to those of our~ansatz in \hyperref[sec-3-2]{Section~3.2}. In both cases, the~integrand has a~pole in~$s$ whose position depends on~$w$, here ${s = M^2 a(w)}$, and integrating over~$w$ turns it into a~branch cut.

To compare the two amplitudes, we always take $M^2 R_5^2 \to \infty$ at fixed $s$, $s_0$ (the~analogue of fixed~$\alpha' s$), and $\kappa^2 R_5/w_{\mathrm{IR}}^2$, so that only $\mathcal{A}_{\mathrm{KK}}$ depends on $M^2 R_5^2$, through $m_n$ and $\kappa_n$.

We first show that, for fixed $\epsilon > 0$, the exact amplitude converges pointwise in~$s$ to the Polchinski--Strassler approximation as $M^2 R_5^2 \to \infty$.
Up to~\eqref{eq-A-limits}, all quantities are evaluated at ${s + i \epsilon}$, and we suppress this argument.
Let $Y_{\mathrm{KK}}(w)$ denote the radial profile of $X$ sourced by two pions and $Y_{\mathrm{PS}}(w)$ the corresponding one obtained by neglecting~$\mathcal{D}(w)$.
The~two profiles satisfy the equations:
\begin{equation} \label{eq-A-eom}
    \big[ \mathcal{R}_0^{-1}(w) + \mathcal{D}(w) \big] \, Y_{\mathrm{KK}}(w) = \kappa \, \phi_0^2(w), \qquad
    \mathcal{R}_0^{-1}(w) \, Y_{\mathrm{PS}}(w) = \kappa \, \phi_0^2(w),
\end{equation}
where $Y_{\mathrm{KK}}(w)$ obeys the Neumann boundary condition $\partial_w Y_{\mathrm{KK}}(w_{\mathrm{IR}}) = 0$, and both profiles vanish as $w \to \infty$.
By \eqref{eq-A-prop} and \eqref{eq-A-APS}, we then have:
\begin{equation} \label{eq-A-XXPS}
    \mathcal{A}_{\mathrm{KK}} = \kappa \int dw \sqrt{-g} \, \phi_0^2(w) \, Y_{\mathrm{KK}}(w), \qquad
    \mathcal{A}_{\mathrm{PS}} = \kappa \int dw \sqrt{-g} \, \phi_0^2(w) \, Y_{\mathrm{PS}}(w).
\end{equation}
To eliminate the source $\kappa \, \phi_0^2(w)$, we use the second equation in \eqref{eq-A-eom} for $\mathcal{A}_{\mathrm{KK}}$ and the~first one for~$\mathcal{A}_{\mathrm{PS}}$.
The terms with $\mathcal{R}_0^{-1}(w)$ then cancel in the difference of the two amplitudes.
Integrating the remaining term ${- \sqrt{-g} \, Y_{\mathrm{PS}}(w) \, \mathcal{D}(w) \, Y_{\mathrm{KK}}(w)}$ by parts, where the boundary terms vanish, we obtain:
\begin{equation} \label{eq-A-diff}
    \mathcal{A}_{\mathrm{KK}} - \mathcal{A}_{\mathrm{PS}} = \int dw \sqrt{-g} \, a(w) \, \partial_w Y_{\mathrm{PS}}(w) \, \partial_w Y_{\mathrm{KK}}(w).
\end{equation}
By the Cauchy--Schwarz inequality, this difference is bounded as follows:
\begin{equation} \label{eq-A-CS}
    \big| \mathcal{A}_{\mathrm{KK}} - \mathcal{A}_{\mathrm{PS}} \big|^2 \leq \int dw \sqrt{-g} \, a(w) \, |\partial_w Y_{\mathrm{PS}}(w)|^2 \, \int dw \sqrt{-g} \, a(w) \, |\partial_w Y_{\mathrm{KK}}(w)|^2.
\end{equation}
Since ${Y_{\mathrm{PS}}(w) = \kappa \, \mathcal{R}_0(w) \, \phi_0^2(w)}$ is known explicitly, it suffices to bound the second integral in \eqref{eq-A-CS} in terms of the first.
To do so without solving for $Y_{\mathrm{KK}}(w)$, we subtract the second equation in \eqref{eq-A-eom} from the first.
We then multiply the result by ${\sqrt{-g} \, \big( Y_{\mathrm{KK}}(w) - Y_{\mathrm{PS}}(w) \big)^*}$ and integrate by parts once more, which gives:
\begin{equation} \label{eq-A-energy}
\begin{split}
    \int dw \sqrt{-g} \, \mathcal{R}_0^{-1}(w) \, &\big| Y_{\mathrm{KK}}(w) - Y_{\mathrm{PS}}(w) \big|^2 \\
    &= \int dw \sqrt{-g} \, a(w) \, \partial_w \big( Y_{\mathrm{KK}}(w) - Y_{\mathrm{PS}}(w) \big)^* \, \partial_w Y_{\mathrm{KK}}(w).
\end{split}
\end{equation}
By the definition of $\mathcal{R}_0^{-1}(w)$, we have ${\mathrm{Re} \, \mathcal{R}_0^{-1}(w) \leq |s| / a(w) = (|s| / \epsilon) \, \mathrm{Im} \, \mathcal{R}_0^{-1}(w)}$ for all~$w$.
Combining this with the real and imaginary parts of \eqref{eq-A-energy}, we obtain:
\begin{equation} \label{eq-A-apriori}
    \int dw \sqrt{-g} \, a(w) \, |\partial_w Y_{\mathrm{KK}}(w)|^2 \leq \bigg( 1 + \frac{|s|}{\epsilon} \bigg) \, \bigg| \int dw \sqrt{-g} \, a(w) \, \partial_w Y_{\mathrm{PS}}^*(w) \, \partial_w Y_{\mathrm{KK}}(w) \bigg|.
\end{equation}
By the Cauchy--Schwarz inequality, the RHS of \eqref{eq-A-apriori} does not exceed $(1 + |s|/\epsilon)$ times the~geometric mean of the two integrals in \eqref{eq-A-CS}.
Hence we find  
\begin{equation}
    \int dw \sqrt{-g} \, a(w) \, |\partial_w Y_{\mathrm{KK}}(w)|^2 \leq \qty(1+ \frac{|s|}{\epsilon})^2 \int dw \sqrt{-g} \, a(w) \, |\partial_w Y_{\mathrm{PS}}(w)|^2,
\end{equation}
and \eqref{eq-A-CS} gives:
\begin{equation} \label{eq-A-bound}
    \big| \mathcal{A}_{\mathrm{KK}} - \mathcal{A}_{\mathrm{PS}} \big| \leq \bigg( 1 + \frac{|s|}{\epsilon} \bigg) \int dw \sqrt{-g} \, a(w) \, |\partial_w Y_{\mathrm{PS}}(w)|^2.
\end{equation}
Setting $w = w_{\mathrm{IR}} \, u$ and using $\phi_0(w) \propto 1/w^3$, the integral on the RHS becomes:
\begin{equation} \label{eq-A-scaling}
    \int dw \sqrt{-g} \, a(w) \, |\partial_w Y_{\mathrm{PS}}(w)|^2 = \frac{1}{M^2 R_5^2} \, \frac{4 \kappa^2 R_5 s_0}{w_{\mathrm{IR}}^2} \int_1^{\infty} du \, u^5 \, \bigg| \partial_u \, \frac{1}{u^4 \, (s + i \epsilon - s_0 u^2)} \bigg|^2.
\end{equation}
For $s > s_0$, the last integral diverges like $\epsilon^{-3}$ as $\epsilon \to 0^+$, so that for small~$\epsilon$, \eqref{eq-A-bound} gives:
\begin{equation} \label{eq-A-limits}
    \big| \mathcal{A}_{\mathrm{KK}}(s + i \epsilon) - \mathcal{A}_{\mathrm{PS}}(s + i \epsilon) \big| \lesssim \frac{\kappa^2 R_5 \, s_0^3}{w_{\mathrm{IR}}^2 \, \epsilon^4 M^2 R_5^2} \to
    \begin{cases}
        0, & \text{for } M^2 R_5^2 \to \infty \text{ at fixed } \epsilon, \\[2pt]
        \infty, & \text{for } \epsilon \to 0^+ \text{ at fixed } M^2 R_5^2.
    \end{cases}
\end{equation}
In the first case, the convergence is not only pointwise but also uniform on any finite interval in~$s$, since \eqref{eq-A-scaling} is bounded there. In the second, the bound is not sharp and thus not conclusive. For ${s < s_0}$, $\mathrm{Re} \, \mathcal{R}_0^{-1}(w)$ is negative, so that \eqref{eq-A-bound} holds without the~factor ${1 + |s|/\epsilon}$ and the~two limits commute. This shows the claim (\textbf{a}).

We now take ${\epsilon \to 0^+}$ first and ${M^2 R_5^2 \to \infty}$ second, at real~${s > s_0}$. Away from its poles, $\mathcal{A}_{\mathrm{KK}}(s)$ is then real and cannot converge to $\mathcal{A}_{\mathrm{PS}}(s)$, which has a~non-zero imaginary part:
\begin{equation} \label{eq-A-lower}
    \big| \mathcal{A}_{\mathrm{KK}}(s) - \mathcal{A}_{\mathrm{PS}}(s) \big| \geq \big| \mathrm{Im} \, \mathcal{A}_{\mathrm{PS}}(s) \big| > 0.
\end{equation}
One might still expect $\mathcal{A}_{\mathrm{KK}}(s)$ to approach the~principal value $\mathrm{Re} \, \mathcal{A}_{\mathrm{PS}}(s)$ (as in~\cite{Armoni:2025dfq, Pyszkowski:2026ojl}), but it does not. As we show below, $\mathcal{A}_{\mathrm{KK}}(s)$ in general does not converge pointwise in~$s$ in the limit $M^2 R_5^2 \to \infty$, since infinitely many of its poles cross~$s$. We~therefore consider real values~$s'$ close to~$s$ and ask by how much $\mathcal{A}_{\mathrm{KK}}(s')$ typically differs from ${\mathrm{Re} \, \mathcal{A}_{\mathrm{PS}}(s')}$. For large $M^2 R_5^2$, we find (keep in mind that $\mathcal{A}_{\mathrm{KK}}(s')$ is real here):
\begin{equation} \label{eq-A-typical}
    \frac{\big| \mathcal{A}_{\mathrm{KK}}(s') - \mathrm{Re} \, \mathcal{A}_{\mathrm{PS}}(s') \big|}{\big| \mathrm{Im} \, \mathcal{A}_{\mathrm{PS}}(s') \big|} \sim \mathcal{O}(1),
\end{equation}
for a~finite fraction of the~values~$s'$ close to~$s$, which does not vanish as ${M^2 R_5^2 \to \infty}$. The~difference is thus typically of the~order of the~imaginary part of $\mathcal{A}_{\mathrm{PS}}(s')$, independently of~$\mathrm{K}(s')$. This is a~genuine effect at real~$s$, which persists for $s'$ within a given distance of~$s$ once $M^2 R_5^2$ is large enough, as made precise in \eqref{eq-A-Re} and~\eqref{eq-A-fraction} below.

We first show that the~poles become dense along the~branch cut as ${M^2 R_5^2 \to \infty}$. If~not, there would be some ${s > s_0}$ and ${d > 0}$ such that all poles stay at a~distance of at least~$d$ from~$s$ for arbitrarily large $M^2 R_5^2$, and \eqref{eq-A-exact} would give:
\begin{equation} \label{eq-A-accumulate}
    \big| \mathrm{Im} \, \mathcal{A}_{\mathrm{KK}}(s + i \epsilon) \big| = \sum_{n=1}^{\infty} \frac{\kappa_n^2 \, \epsilon}{(s - m_n^2)^2 + \epsilon^2} \leq \frac{\epsilon}{d^2} \sum_{n=1}^{\infty} \kappa_n^2.
\end{equation}
By \eqref{eq-A-sumrule}, the~RHS does not depend on $M^2 R_5^2$. Taking ${M^2 R_5^2 \to \infty}$ at fixed~$\epsilon$, \eqref{eq-A-limits} then implies the~same bound for ${| \mathrm{Im} \, \mathcal{A}_{\mathrm{PS}}(s + i \epsilon) |}$. This contradicts ${\mathrm{Im} \, \mathcal{A}_{\mathrm{PS}}(s) \neq 0}$ as ${\epsilon \to 0^+}$. The~number of poles below any given ${s > s_0}$ thus grows without bound. Since $-\mathcal{D}(w)$ in \eqref{eq-A-modes} is positive and suppressed by $1/(M^2 R_5^2)$ at fixed~$s_0$, each $m_n^2$ decreases continuously with $M^2 R_5^2$, and infinitely many poles have to cross~$s$.

Each time a~pole crosses~$s$, $\mathcal{A}_{\mathrm{KK}}(s)$ diverges with opposite signs on either side, unless the~coupling $\kappa_n$ of the~mode vanishes at the~crossing. Since $\kappa_n$ is analytic in $M^2 R_5^2$, this can happen for at most countably many values of~$s$. For all other ${s > s_0}$, the~exact amplitude is thus unbounded from above and below and has no pointwise limit as ${M^2 R_5^2 \to \infty}$.

We can still ask which values the~exact amplitude typically takes around~$s$. A~useful analogy is the~function ${\tan (N x)}$, which in general has no~limit at fixed~$x$ as ${N \to \infty}$. However, the~fraction of values of~$x$ within a fixed interval at which it lies below a~given real~$c$ does have a~limit.\footnote{It is this fraction, and not the presence of poles, that matters. For example, ${N^{-1} \tan (N x)}$ also takes every real value between two of its poles, but the fraction of~$x$ at which its modulus exceeds a given positive number vanishes as ${N \to \infty}$.} For the~exact amplitude, we define a weighted fraction by:
\begin{equation} \label{eq-A-F}
    F_\delta(c) \coloneqq \frac{1}{\pi} \int_{-\infty}^{\infty} ds' \, \frac{\delta}{(s' - s)^2 + \delta^2} \, \Theta \big( c - \mathcal{A}_{\mathrm{KK}}(s') \big).
\end{equation}
This is the~measure of~$s'$ on the real line for which ${\mathcal{A}_{\mathrm{KK}}(s') \leq c}$, weighted by a~Lorentzian of half-width~$\delta$ around~$s$.
This quantity estimates the fraction of $s'$ in $[s-\delta, s+\delta]$ such that $\mathcal{A}_{\mathrm{KK}}(s') \leq c$.
We~first determine $F_\delta(c)$ at finite $M^2 R_5^2$ and then take ${M^2 R_5^2 \to \infty}$.

For ${\eta > 0}$, the~imaginary part of ${\mathcal{A}_{\mathrm{KK}}(s' + i \eta)}$ is negative, so that ${\arg \big( \mathcal{A}_{\mathrm{KK}}(s' + i \eta) - c \big)}$ lies between $-\pi$ and~$0$. It~is a~bounded harmonic function in the~upper half-plane, and its~boundary value away from the~poles gives the~step function:
\begin{equation} \label{eq-A-arg}
    \Theta \big( c - \mathcal{A}_{\mathrm{KK}}(s') \big) = - \frac{1}{\pi} \lim_{\eta \to 0^+} \arg \big( \mathcal{A}_{\mathrm{KK}}(s' + i \eta) - c \big).
\end{equation}
Recall that for a bounded harmonic function $u(s + i\eta)$ on the upper half-plane, the function at a point on the half-plane is related to its boundary value through the Poisson formula
\begin{equation}
    u(s + i\eta) = \frac{1}{\pi} \int_{-\infty}^\infty ds^\prime \frac{\eta}{(s^\prime -s)^2 + \eta^2} u(s^\prime).
\end{equation}
Hence, at any finite $M^2 R_5^2$:
\begin{equation} \label{eq-A-window}
    F_\delta(c) = - \frac{1}{\pi} \arg \big( \mathcal{A}_{\mathrm{KK}}(s + i \delta) - c \big) = \frac{1}{2} + \frac{1}{\pi} \arctan \frac{c - \mathrm{Re} \, \mathcal{A}_{\mathrm{KK}}(s + i \delta)}{\big| \mathrm{Im} \, \mathcal{A}_{\mathrm{KK}}(s + i \delta) \big|}.
\end{equation}
This relies on ${\mathrm{Im} \, \mathcal{A}_{\mathrm{KK}}(s + i \delta) < 0}$ for ${\delta > 0}$, which holds since all residues $\kappa_n^2$ are positive. 

We can now make \eqref{eq-A-typical} precise. For any ${r_2 > r_1 > 0}$, we consider the~subset of values of~$s'$ around~$s$ for which:
\begin{equation} \label{eq-A-Re}
    r_1 \, \big| \mathrm{Im} \, \mathcal{A}_{\mathrm{PS}}(s) \big| < \big| \mathcal{A}_{\mathrm{KK}}(s') - \mathrm{Re} \, \mathcal{A}_{\mathrm{PS}}(s) \big| < r_2 \, \big| \mathrm{Im} \, \mathcal{A}_{\mathrm{PS}}(s) \big|.
\end{equation}
As ${\delta \to 0^+}$, only values~$s'$ arbitrarily close to~$s$ contribute, so that we can replace $\mathcal{A}_{\mathrm{PS}}(s)$ by $\mathcal{A}_{\mathrm{PS}}(s')$ in \eqref{eq-A-Re}, which then states that the~ratio in~\eqref{eq-A-typical} lies between $r_1$ and~$r_2$. The~fraction follows from $F_\delta(c)$ in \eqref{eq-A-window} at ${c = \mathrm{Re} \, \mathcal{A}_{\mathrm{PS}}(s) \pm r_i \, | \mathrm{Im} \, \mathcal{A}_{\mathrm{PS}}(s) |}$ for ${i = 1, 2}$. By~\eqref{eq-A-limits}, $\mathcal{A}_{\mathrm{KK}}(s + i \delta)$ converges to $\mathcal{A}_{\mathrm{PS}}(s + i \delta)$ as ${M^2 R_5^2 \to \infty}$ at fixed~$\delta$, and the~latter tends to $\mathcal{A}_{\mathrm{PS}}(s)$ as ${\delta \to 0^+}$. In this order of limits, the~fraction thus tends to:
\begin{equation} \label{eq-A-fraction}
    \frac{2}{\pi} \, \big( \arctan r_2 - \arctan r_1 \big).
\end{equation}
For example, this is one half for ${r_1 = 1}$ and ${r_2 \to \infty}$, so that for half of the~values~$s'$ around~$s$, and not only near the~poles, the ratio $|\mathcal{A}_{\mathrm KK}(s^\prime) - \mathrm{Re} \ \mathcal{A}_{\mathrm PS}(s)| /|\mathrm{Im} \ \mathcal{A}_{\mathrm PS}(s)|$ exceeds one. At typical values of~$s$, the~error of the~principal value is thus set by the~imaginary part of the~approximation and is not suppressed by $1/(M^2 R_5^2)$. This concludes the discussion of (\textbf{b}).

This leaves open the~possibility that the~principal value is a~good approximation away from the~poles if ${| \mathrm{Im} \, \mathcal{A}_{\mathrm{PS}}(s) |}$ is much smaller than ${| \mathrm{Re} \, \mathcal{A}_{\mathrm{PS}}(s) |}$. In the~toy model, this is the~case for ${s \gg s_0}$, where the~ratio of the~two is ${3 \pi \, (s_0/s)^3}$ to leading order in $s_0/s$ by \eqref{eq-A-cut}. This suppression is specific to the~toy model, where the~pole in $w$ of $\mathcal{R}_0(w)$ moves towards the~boundary as $s$ grows, while \eqref{eq-A-APS} is dominated by ${w \sim w_{\mathrm{IR}}}$. For our ansatz in \hyperref[sec-3-2]{Section~3.2}, the~imaginary part of the~amplitude is not suppressed in~$s$ relative to the~real part in the high-energy fixed-angle regime, since both scale with the~same power of~$s$. It may, however, still be numerically suppressed depending on the~process and the~scattering angle, and whether the~principal value is then a~good approximation has to be checked in practice. However, relying on a small imaginary part would still require the argument
leading to \eqref{eq-A-fraction} to carry over to our ansatz. The argument may fail there, since~\eqref{eq-A-window} needs positive residues, while the residues of $\mathcal{S}_-$ have no definite sign.

Now we will explain the claim (\textbf{c}).
While $\mathcal{A}_{\mathrm{KK}}(s)$ does not converge to $\mathcal{A}_{\mathrm{PS}}(s)$ pointwise, it does once both are integrated against a~test function~$f(s)$. More precisely, for any real, continuously differentiable $f(s)$ that vanishes outside of a~finite interval and does not depend on $M^2 R_5^2$, we~find:
\begin{equation} \label{eq-A-avg}
    \lim_{M^2 R_5^2 \to \infty} \int_{-\infty}^{\infty} ds \, f(s) \, \mathcal{A}_{\mathrm{KK}}(s+i\epsilon) = \int_{-\infty}^{\infty} ds \, f(s) \, \mathcal{A}_{\mathrm{PS}}(s+i\epsilon).
\end{equation}

To derive \eqref{eq-A-avg}, we have to exchange the limits $\epsilon \to 0^+$ and $M^2 R_5^2 \to \infty$, since \eqref{eq-A-limits} implies convergence only at fixed ${\epsilon > 0}$. This is allowed if the integral of $f(s) \, \mathcal{A}_{\mathrm{KK}}(s + i \epsilon)$ converges uniformly in $M^2 R_5^2$ as $\epsilon \to 0^+$. To show this, we integrate each term in \eqref{eq-A-exact} by parts, which gives no boundary terms, since $f(s)$ vanishes outside of a finite interval:
\begin{equation} \label{eq-A-log}
    \int_{-\infty}^{\infty} ds \, \frac{f(s)}{s + i \epsilon - m_n^2} = - \int_{-\infty}^{\infty} ds \, f'(s) \, \ln \frac{s + i \epsilon - m_n^2}{s_0}.
\end{equation}
The pole is thus traded for a logarithm, whose singularity at ${s = m_n^2}$ is integrable, so that the RHS converges uniformly in $m_n^2$ as ${\epsilon \to 0^+}$. Its limit is the contribution of the $n$-th mode in \eqref{eq-A-exact-real}. As the sum of all residues is fixed by \eqref{eq-A-sumrule}, the~integral of ${f(s) \, \mathcal{A}_{\mathrm{KK}}(s + i \epsilon)}$ then converges uniformly in $M^2 R_5^2$. We~can therefore first take ${M^2 R_5^2 \to \infty}$ at fixed~$\epsilon$, where \eqref{eq-A-limits} holds uniformly on finite intervals in~$s$, and then ${\epsilon \to 0^+}$, which gives \eqref{eq-A-avg}.

Finally, note that \eqref{eq-A-avg} relies on the~amplitude entering linearly. The~analogous relation fails for cross sections at tree level, since the integral of ${f(s) \, |\mathcal{A}_{\mathrm{KK}}(s + i \epsilon)|^2}$ diverges like $1/\epsilon$ from the square of each pole.


\section{Derivation of the Odd-Intrinsic-Parity Field-Theory Amplitude} \label{appex-B}

In this appendix, we outline the computation of the tree-level flavour-ordered amplitude $\mathcal{S}_{-}^{\mathrm{FT}}$ of four gauge bosons, which enters our ansatz through \eqref{eq-3-dress}. We consider the YM--CS theory \eqref{eq-2-action} in five-dimensional Minkowski space. As discussed in \hyperref[sec-2]{Section 2}, the YM term is even and the CS term is odd under intrinsic parity, so that only diagrams with a single CS vertex contribute to the odd-intrinsic-parity sector.

As in \hyperref[sec-3-1]{Section 3.1}, $p_{M}^{(i)}$ and $\zeta_{M}^{(i)}$ denote the incoming five-dimensional momentum and the polarisation of the $i$-th gauge boson, and $M_{MN}^{(i)} = p_{M}^{(i)} \zeta_{N}^{(i)} - p_{N}^{(i)} \zeta_{M}^{(i)}$. The gauge bosons satisfy the on-shell conditions $\big( p^{(i)} \big)^2 = p^{(i)} \cdot \zeta^{(i)} = 0$ for $i = 1, \dots, 4$, and momentum conservation gives $\sum_{i=1}^{4} p_{M}^{(i)} = 0$.

The amplitude is the sum of the quartic CS contact diagram and of the $s$- and $t$-channel exchange diagrams with one YM and one CS cubic vertex. For on-shell external legs $i$ and $j$, and with the index $M$ of the exchanged gauge boson left free, the cubic vertices are given by:
\begin{align}
    J_{\mathrm{YM}}^{(i,j) M} &= -2 \kappa_1 \Big[ \big( \zeta^{(i)} \cdot \zeta^{(j)} \big) \big( p^{(i)} - p^{(j)} \big)^{M} + 2 \big( \zeta^{(i)} \cdot p^{(j)} \big) \zeta^{(j) M} - 2 \big( \zeta^{(j)} \cdot p^{(i)} \big) \zeta^{(i) M} \Big], \label{eq-appexB-JYM} \\
    J_{\mathrm{CS}}^{(i,j) M} &= -\frac{3 \kappa_2}{4} \, \epsilon^{MNPQR} \, M_{NP}^{(i)} \, M_{QR}^{(j)}. \label{eq-appexB-JCS}
\end{align}
Here, we stripped off the flavour factor $\operatorname{tr} \big( T^{a_i} T^{a_j} T^{a} \big)$, where $T^{a}$ are the $\mathrm{U}(N_f)$ generators. Summing over $a$ with the completeness relation $\sum_a \operatorname{tr} ( X T^{a} ) \operatorname{tr} ( T^{a} Y ) = \frac{1}{2} \operatorname{tr} ( X Y )$ for any matrices $X$ and $Y$, we find that the coefficient of $\operatorname{tr} \big( T^{a_1} T^{a_2} T^{a_3} T^{a_4} \big)$ is:
\begin{equation} \label{eq-appexB-local}
\begin{aligned}
    \mathcal{S}_{-}^{\mathrm{FT}} = - \bigg[ &\frac{J_{\mathrm{YM}}^{(1,2)} \cdot J_{\mathrm{CS}}^{(3,4)} + J_{\mathrm{CS}}^{(1,2)} \cdot J_{\mathrm{YM}}^{(3,4)}}{2 \kappa_1 \, s} + \frac{J_{\mathrm{YM}}^{(2,3)} \cdot J_{\mathrm{CS}}^{(4,1)} + J_{\mathrm{CS}}^{(2,3)} \cdot J_{\mathrm{YM}}^{(4,1)}}{2 \kappa_1 \, t} \\
    &+ \frac{3 \kappa_2}{2} \, \epsilon^{MNPQR} \, \zeta_{M}^{(1)} \zeta_{N}^{(2)} \zeta_{P}^{(3)} \zeta_{Q}^{(4)} \, \big( p^{(1)} - p^{(2)} + p^{(3)} - p^{(4)} \big)_{R} \bigg],
\end{aligned}
\end{equation}
where the last term is the contact diagram from the quartic CS term $A^3 dA$ in \eqref{eq-2-action}.

Using momentum conservation and the on-shell conditions, we find that this amplitude can be written in the manifestly gauge-invariant form:
\begin{equation} \label{eq-appexB-leading}
    \mathcal S_{-}^{\mathrm{FT}} = \frac{3 \kappa_2}{s \, t}
    \biggg[
    \begin{aligned}
        &\epsilon^{M_3 M_1 N_1 M_2 N_2} \, \eta^{N_3 M_4} \, \eta^{N_4 Q} \, p_{Q}^{(2)} \\
        &+ \epsilon^{M_1 M_3 N_3 M_4 N_4} \, \eta^{N_1 M_2} \, \eta^{N_2 Q} \, p_{Q}^{(4)}
    \end{aligned}
    \biggg] \prod_{i=1}^{4} M_{M_i N_i}^{(i)}.
\end{equation}
The full amplitude is obtained by summing over the flavour orderings, as in \eqref{eq-3-full}.


\section{Derivation of the Superstring Amplitude with RR Flux} \label{appex-C}

In this appendix, we derive the disk amplitude \eqref{eq-4-result} of four gauge bosons on D8-branes in ten-dimensional Minkowski space, to first order in a constant RR flux background in type~IIA superstring theory. Our starting point is a five point disk correlator with four open string gauge boson vertex operators on the boundary and one closed string RR form vertex in the interior. Taking the RR momentum equal to zero at fixed field strength, we interpret the resulting expression as the contribution to the four-gauge-boson amplitude in the constant RR background. We first describe the worldsheet conventions, which follow \cite{Sen:2021tpp, Alexandrov:2021shf, Alexandrov:2021dyl, Barman:2026jjm}, and then specify the setup, the kinematics and the vertex operators. We compute the amplitude as a worldsheet correlator in a fixed gauge, which factorises into the correlators of worldsheet bosons and fermions together with the ghosts, superghosts, and spin fields. We set $\alpha' = 1$ until the end, where we restore it.

\subsection{\texorpdfstring{{Worldsheet Setup}}{Worldsheet Setup}}

We work in the RNS formulation of type IIA superstring theory \cite{Polchinski:1998rr}. In this appendix, uppercase Latin letters $M, N, \ldots$ label ten-dimensional Lorentz indices ranging from 0 to 9 (note that this is different from the convention in \hyperref[sec-1]{Section~1}).
We use the mostly-plus sign convention for the Minkowski metric $\eta_{MN}$.

The matter sector consists of ten scalar fields $X^M$ and their left- and
right-moving fermionic partners $\psi^M$ and $\bar\psi^M$, where a bar denotes an antiholomorphic field before the doubling trick is applied.  The ghost sector
contains the Grassmann-odd diffeomorphism ghosts $b, c, \bar b, \bar c$ and the
Grassmann-even superconformal ghosts
$\beta, \gamma, \bar\beta, \bar\gamma$.  We bosonise the superconformal ghosts as \cite{Friedan:1985ge}:
\begin{equation} \label{eq:bosonization}
    \beta = \partial\xi \, e^{-\phi}, \qquad \gamma = \eta \, e^{\phi}, \qquad \bar\beta = \bar\partial\bar\xi \, e^{-\bar\phi}, \qquad \bar\gamma = \bar\eta \, e^{\bar\phi}.
\end{equation}
The fields $\xi$ and $\eta$ are Grassmann odd.  We take $e^{q\phi}$ to be
Grassmann even for even integral $q$ and Grassmann odd for odd integral $q$.

The non-vanishing holomorphic OPEs are:
\begin{equation} \label{eq:d8-opes}
\begin{aligned}
    \partial X^M(z) \, \partial X^N(w) &\sim -\frac{\eta^{MN}}{2(z-w)^2}, & \qquad \psi^M(z) \, \psi^N(w) &\sim -\frac{\eta^{MN}}{2(z-w)}, \\[1ex]
    c(z) \, b(w) &\sim \frac{1}{z-w}, & \qquad e^{q_1\phi(z)} \, e^{q_2\phi(w)} &\sim (z-w)^{-q_1 q_2} \, e^{(q_1+q_2)\phi(w)}.
\end{aligned}
\end{equation}
We denote the holomorphic BRST charge by $Q_B$.\footnote{The BRST current and its contour integral are:
\[
 j_B(z)=c(T_{\mathrm m}+T_{\beta\gamma})+\gamma T_F+bc\,\partial c-\tfrac14\gamma^2 b,
 \qquad Q_B=\oint\frac{dz}{2\pi i}\,j_B(z).
\]
Here, $T_{\mathrm m}$ and $T_{\beta\gamma}$ are the matter and superghost stress tensors, respectively, and $T_F=-\psi^M\partial X_M$ is the matter supercurrent. Normal ordering is implicit.}
The picture-changing operator is:
\begin{equation} \label{eq:d8-pco}
    \mathcal{X}(z) = 2 \{ Q_B, \xi(z) \} = 2c \, \partial\xi + 2e^{\phi} \, T_F - \frac12 \, (\partial\eta) \, e^{2\phi} b - \frac12 \, \partial \big( \eta \, e^{2\phi} b \big).
\end{equation}
For $z = u+iv$ in the upper half-plane $\mathbb{H}$, the measure is $d^2z = 2 \, du \, dv$.

The chiral gamma blocks obey, with unit weight in the antisymmetrisation:
\begin{equation} \label{eq:d8-gamma-conventions}
\begin{gathered}
    (\Gamma^M)^{\alpha\gamma} (\Gamma^N)_{\gamma\beta} + (\Gamma^N)^{\alpha\gamma} (\Gamma^M)_{\gamma\beta} = 2 \eta^{MN} \delta^\alpha{}_\beta, \\
    \Gamma^{M_1 \cdots M_r} = \Gamma^{[M_1} \cdots \Gamma^{M_r]}, \qquad \big( \Gamma^{01 \cdots 9} \big)^\alpha{}_\beta = +\delta^\alpha{}_\beta, \qquad \big( \Gamma^{01 \cdots 9} \big)_\alpha{}^\beta = -\delta_\alpha{}^\beta.
\end{gathered}
\end{equation}
Thus, the spin fields \(S^\alpha\) and \(S_\alpha\) have positive and negative chirality,
respectively.  The RR vertex operator below uses a left-moving \(S_\alpha\)
and a right-moving \(\bar S^\beta\).
Spinor indices alternate in gamma products. The spin-field OPE needed below is:
\begin{equation} \label{eq:d8-spin-ope}
    \psi^M(z) \, e^{-\phi/2} S_\alpha(w) \sim \frac{i}{2} \, (z-w)^{-1/2} \, (\Gamma^M)_{\alpha\beta} \, e^{-\phi/2} S^\beta(w).
\end{equation}

After Wick rotation to Euclidean target space, we replace $\eta_{MN}$ by $\delta_{MN}$. In the Euclidean correlator, we continue the time components:
\begin{equation} \label{eq:d8-wick}
    X_E^0 = iX^0, \qquad \psi_E^0 = i\psi^0, \qquad \Gamma_E^0 = i\Gamma^0, \qquad q_E^0 = iq^0,
\end{equation}
where $q^M$ is any of the momenta below, with all other components unchanged. The RR tensor is continued tensorially, equivalently by continuing its gamma-matrix slash.

We consider coincident D8-branes in ten-dimensional Minkowski space along $x^0, \ldots, x^8$, with one Dirichlet direction $x^9$. The choice of a constant RR four-form field strength $F_{5678}$ is motivated by the D4/D8 model, where the D8-branes wrap an $S^4$ threaded by RR four-form flux. Here, we model the
four internal directions by the flat directions $x^5,\ldots,x^8$. The open strings that correspond to the gauge bosons have momenta $k^{(i)}$ and polarisations $\zeta^{(i)}$ along $x^0, \ldots, x^4$. We insert the RR vertex operator at momentum $p = 0$, as a constant background, and obtain the four-point amplitude of the gauge bosons, with the Mandelstam variables of \hyperref[sec-1]{Section~1} and:
\begin{equation} \label{eq:mandelstam_def}
    \sum_{i=1}^{4} k^{(i)} = 0, \qquad s + t + u = 0.
\end{equation}

The doubling trick uses the reflection matrix of the D8-branes, which for vectors is:
\begin{equation} \label{eq:d8-reflection}
    D^M{}_N = \operatorname{diag}(+1, \ldots, +1, -1), \qquad D^2 = \mathbf{1}.
\end{equation}
For a brane at the origin, the doubling rules are \cite{Garousi:1996ad}:
\begin{equation} \label{eq:d8-doubling}
    \bar{X}^M(\bar z) \longrightarrow D^M{}_N X^N(\bar z), \quad \bar\psi^M(\bar z) \longrightarrow D^M{}_N \psi^N(\bar z), \quad \bar{c}(\bar z) \longrightarrow c(\bar z), \quad e^{q\bar\phi(\bar z)} \longrightarrow e^{q\phi(\bar z)}.
\end{equation}
In type IIA superstring theory, the left- and right-moving Ramond sectors have opposite chiralities.  For the spin fields, we choose the doubling rule of \cite{Alexandrov:2021shf, Alexandrov:2021dyl}, which for the oriented D8-branes takes the following form:
\begin{equation} \label{eq:d8-spin-doubling}
\begin{aligned}
    e^{-\bar\phi/2} \bar{S}^\beta(\bar z) &\longrightarrow (M_{8,E})^{\beta\delta} \, e^{-\phi/2} S_\delta(\bar z), \\
    (M_{8,E})^{\beta\delta} &= \frac{1}{9!} \, v_{M_0 \cdots M_8} \big( \Gamma_E^{M_0 \cdots M_8} \big)^{\beta\delta} = \big( \Gamma_E^{0 \cdots 8} \big)^{\beta\delta},
\end{aligned}
\end{equation}
where $M_{8,E}$ is the reflection matrix for the spin fields and $v$ is the volume form of the D8-branes, with $v_{01 \cdots 8} = 1$. With
\eqref{eq:d8-wick}, $M_{8,E}=i\Gamma^{0\cdots8}$.  This fixed phase is
kept inside \(\mathcal R_{(4,8)}\) below.
On the upper chiral block of \eqref{eq:d8-gamma-conventions}:
\begin{equation} \label{eq:d8-M8-dual}
    \big( \Gamma_E^{01 \cdots 9} \big)^\alpha{}_\beta = i \delta^\alpha{}_\beta, \qquad (M_{8,E})^{\alpha\beta} = i \big( \Gamma_E^9 \big)^{\alpha\beta}.
\end{equation}

All open-string momenta and polarisations are tangent to the D8-branes and obey:
\begin{equation} \label{eq:d8-open-data}
    \big( k^{(i)} \big)^2 = 0, \qquad k^{(i)} \cdot \zeta^{(i)} = 0, \qquad M^{(i)}_{MN} = k^{(i)}_M \zeta^{(i)}_N - k^{(i)}_N \zeta^{(i)}_M.
\end{equation}
Here, $M^{(i)}_{MN}$ is the tensor \eqref{eq-3-M}, with the momenta $p^{(i)}_M$ there replaced by $k^{(i)}_M$. Up to the couplings and the Chan--Paton matrices, the vertex operators of the gauge bosons in the $-1$ and $0$ pictures are:
\begin{align}
    V_A^{(-1)}(x) &= i\sqrt2 \, c \, \zeta_M \, e^{-\phi} \psi^M \, e^{2ik\cdot X}(x), \label{eq:d8-open-minus-one} \\
    U_A^{(0)}(x) &= i\sqrt2 \, \big( \zeta_M \partial X^M + i M_{MN} \psi^M \psi^N \big) \, e^{2ik\cdot X}(x), \label{eq:d8-open-zero}
\end{align}
with $k$, $\zeta$ and $M$ as in \eqref{eq:d8-open-data}.\footnote{
For completeness, acting once with the picture-changing operator \eqref{eq:d8-pco} on the vertex operator in the $-1$ picture gives the one in the $0$ picture.}

The RR potential is the type IIA three-form $C_3$.  Its integrated vertex operator in the
$(-\tfrac12,-\tfrac12)$ picture contains the four-form
field strength $F_4$:
\begin{align}
    U_{C_3}^{(-1/2,-1/2)}(z, \bar z) &= e^{-\phi/2} S_\alpha(z) \, e^{-\bar\phi/2} \bar{S}^\beta(\bar z) \, \big( \mathcal{F}_{(4)} \big)^\alpha{}_\beta \, e^{ip\cdot X(z, \bar z)}, \label{eq:d8-rr-vertex} \\
    \big( \mathcal{F}_{(4)} \big)^\alpha{}_\beta &= \frac{1}{4!} \, F_{MNPQ} \, \big( \Gamma^{MNPQ} \big)^\alpha{}_\beta. \label{eq:d8-four-form}
\end{align}
The polarisation is the field strength $F_{MNPQ}$ itself \cite{Billo:2008sp}. Of the RR field strengths of type IIA superstring theory, only $F_4$ is turned on.  Its physical-state
conditions are:
\begin{equation} \label{eq:d8-rr-conditions}
    p^2 = 0, \qquad p^M F_{MNPQ} = 0, \qquad p_{[R} F_{MNPQ]} = 0.
\end{equation}
For a field strength whose only nonzero component is $F_{5678}$, the physical-state conditions \eqref{eq:d8-rr-conditions} require $p=0$. We therefore consider a zero-momentum RR insertion
describing a constant background field strength. For convenience, we retain the dependence on $p$ in the bosonic Wick contractions and set $p=0$ before performing the worldsheet integrals. After the doubling trick, the flux and the reflection matrix for the spin fields combine into the matrix:
\begin{equation} \label{eq:d8-R-matrix}
    \mathcal{R}_{(4,8)}^{\alpha\delta} \coloneqq \big( \mathcal{F}_{(4)} \big)^\alpha{}_\beta \, (M_{8,E})^{\beta\delta}.
\end{equation}

\subsection{Disk Correlator}
The amplitude is a disk correlator of four open-string vertex operators on the boundary and the RR vertex operator in the interior.
The picture numbers on the disk must add up to $-2$.\footnote{This rule follows from the background charge of the bosonised superghost $\phi$ \cite{Friedan:1985ge, Polchinski:1998rr}.
Here, leg~4 contributes $-1$ and the left- and right-moving parts of the RR vertex operator contribute $-\tfrac12$ each.
For more detail, see equation (B.4) of~\cite{FarooghMoosavian:2019yke}.}
We therefore take open-string leg 4 in the $-1$ picture, the other three in the $0$ picture and the RR vertex operator in the $(-\tfrac12,-\tfrac12)$ picture.
For the ordering $(1,2,3,4)$ of the open-string vertex operators, the gauge-fixed amplitude is:
\begin{equation} \label{eq:d8-gauge-fixed}
\begin{split}
    \mathcal{S}_{\mathrm{D8}}(1,2,3,4) = \mathcal{N}_{\mathrm{D8}} \int_0^1 dx \int_{\mathbb{H}} d^2z \, \Big\langle & cU_A^{(0)}(x_1) \, U_A^{(0)}(x_2) \, cU_A^{(0)}(x_3) \\
    & \times V_A^{(-1)}(x_4) \, U_{C_3}^{(-1/2,-1/2)}(z, \bar z) \Big\rangle,
\end{split}
\end{equation}
where $\mathcal{N}_{\mathrm{D8}}$ is a normalisation that we do not determine.
We have fixed $x_1 = 0$, $x_3 = 1$ and $x_4 = \infty$, while $x_2 = x$ is integrated over.
The full amplitude is the sum over the six cyclically inequivalent orderings, each multiplied by the corresponding trace, as in \eqref{eq-3-full}.

With the vertex operators written out, the doubling trick turns the correlator into one on the complex plane $\mathbb{C}$ instead of $\mathbb{H}$. Up to an overall constant, it reads:
\begin{equation}
\begin{split}
    & \big\langle c(x_1) \, c(x_3) \, c(x_4) \big\rangle \, \bigg\langle \prod_{i=1}^{3} \Big[ \Big( \zeta^{(i)}_M \partial X^M + i M^{(i)}_{MN} \psi^M \psi^N \Big) \, e^{2ik^{(i)} \cdot X}(x_i) \Big] \\
    & \qquad \times \zeta^{(4)}_M \, e^{-\phi} \psi^M \, e^{2ik^{(4)} \cdot X}(x_4) \; e^{-\phi/2} S_\alpha(z) \; e^{-\phi/2} S_\beta(\bar z) \; e^{ip \cdot X(z)} \, e^{iDp \cdot X(\bar z)} \bigg\rangle \, \mathcal{R}_{(4,8)}^{\alpha\beta}.
\end{split}
\end{equation}

We first compute the fermionic correlators.
With the currents $J_{f}(x) = f_{MN} \psi^M \psi^N(x)$, which appear in the vertex operators in the $0$ picture with $f = M^{(i)}$, they are of the form:
\begin{equation}
    \bigg\langle \prod_{i \in T} J_{M^{(i)}}(x_i) \; e^{-\phi} \, \zeta^{(4)} \!\cdot \psi(x_4) \; e^{-\phi/2} S_\alpha(z) \; e^{-\phi/2} S_\beta(\bar z) \bigg\rangle, \qquad T \subset \{1, 2, 3\}.
\end{equation}
One method to compute them is to start from the three-point function:
\begin{equation}
    \Big\langle e^{-\phi} \, \zeta^{(4)} \!\cdot \psi(x_4) \; e^{-\phi/2} S_\alpha(z) \; e^{-\phi/2} S_\beta(\bar z) \Big\rangle \propto \frac{\zeta^{(4)}_M \, (\Gamma^M)_{\alpha\beta}}{(x_4-z)(x_4-\bar z)(z-\bar z)},
\end{equation}
and to apply repeatedly the OPEs \cite{Kostelecky:1986xg}:
\begin{equation}
\begin{split}
    J_{f}(x) \, J_{g}(0) &\sim \frac{f \cdot g}{2x^2} - \frac{J_{[f,g]}(0)}{x}, \\[1ex]
    J_f(x) \; \zeta \cdot \psi(0) &\sim \frac{(\zeta \cdot f) \cdot \psi(0)}{x}, \\[1ex]
    J_f(x) \; e^{-\phi/2} S_\alpha(0) &\sim \frac{\big( \Gamma(f) \, e^{-\phi/2} S \big)_\alpha(0)}{4x},
\end{split}
\end{equation}
which reduce the higher-point correlators to lower-point ones, with the definitions:
\begin{align} \label{eq:d8-defs}
    f \cdot g = &f_{MN} g^{NM}, \quad (\zeta \cdot f)_N = \zeta^M f_{MN}, \nonumber\\
    [f,g]_{MN} = &f_{MP} g^{P}{}_{N} - g_{MP} f^{P}{}_{N}, \quad \Gamma(f) = f_{MN} \Gamma^{MN}.
\end{align}

Each term of these correlators is proportional to an antisymmetrised product $\Gamma^{M_1 \cdots M_m}$, which has one gamma matrix for each unpaired fermion and is contracted with $\mathcal{R}_{(4, 8)}$.
For our flux, $\mathcal{F}_{(4)} = F_{5678} \, \Gamma^{5678}$, so that by \eqref{eq:d8-M8-dual}, $\mathcal{R}_{(4, 8)}$ is proportional to $F_{5678} \, \Gamma^{5678} \, \Gamma^{9}$.
Since the open-string momenta and polarisations lie along $x^0, \ldots, x^4$, the indices of $\Gamma^{M_1 \cdots M_m}$ take the values $M_i = 0, \ldots, 4$, and the chiral trace of $\Gamma^{5678} \, \Gamma^{9} \, \Gamma^{M_1 \cdots M_m}$ is non-zero only if this product is proportional to $\Gamma^{01 \cdots 9}$.
This is the flux selection rule:
\begin{equation} \label{eq:d8-trace}
    \mathcal{R}_{(4,8)}^{\alpha\beta} \, \big( \Gamma^{M_1 \cdots M_m} \big)_{\alpha\beta} \propto \delta_{m,5} \, F_{5678} \, \epsilon^{M_1 \cdots M_5},
\end{equation}
with $\epsilon^{M_1 \cdots M_5}$ the Levi-Civita symbol of \hyperref[sec-1]{Section~1}.

The selection rule leaves only the terms with exactly five unpaired gamma matrices.
They come from the correlators with two currents or three currents $J$.
The correlators with fewer currents have at most three gamma matrices and do not contribute.
For the same reason, the amplitudes of one and of two gauge bosons vanish at this order in the flux.
With a common constant of proportionality, the remaining terms read:
\begin{equation}
\label{eq:d8-structures}
    \begin{split}
        & \Big\langle J_{M^{(i)}}(x_i) \, J_{M^{(j)}}(x_j) \; e^{-\phi} \, \zeta^{(4)} \!\cdot \psi(x_4) \; e^{-\phi/2} S_\alpha(z) \; e^{-\phi/2} S_\beta(\bar z) \Big\rangle \bigg|_{\Gamma^{(5)}} \\
        & \qquad \propto \frac{(z-\bar{z}) \; \Gamma \big( \zeta^{(4)} \wedge M^{(i)} \wedge M^{(j)} \big)_{\alpha\beta}}{|x_i-z|^2 \, |x_j-z|^2 \, |x_4-z|^2}, \\[1ex]
        & \Big\langle J_{M^{(1)}}(x_1) \, J_{M^{(2)}}(x_2) \, J_{M^{(3)}}(x_3) \; e^{-\phi} \, \zeta^{(4)} \!\cdot \psi(x_4) \; e^{-\phi/2} S_\alpha(z) \; e^{-\phi/2} S_\beta(\bar z) \Big\rangle \bigg|_{\Gamma^{(5)}} \\
        & \qquad \propto \frac{z-\bar{z}}{2 \prod_{a=1}^{4} |x_a-z|^2} \, \bigg[ \sum_{i=1}^{3} g_{i4} \, \Gamma \big( (\zeta^{(4)} \!\cdot M^{(i)}) \wedge M^{(j)} \wedge M^{(k)} \big)_{\alpha\beta} \\
        & \qquad \qquad \qquad \qquad \qquad \qquad - \sum_{i<j} g_{ij} \, \Gamma \big( \zeta^{(4)} \wedge [M^{(i)}, M^{(j)}] \wedge M^{(k)} \big)_{\alpha\beta} \bigg],
    \end{split}
\end{equation}
where $|_{\Gamma^{(5)}}$ denotes the terms with five gamma matrices and $(i, j, k)$ is a permutation of $(1, 2, 3)$. For an $r$-form $\omega$ and the positions $x_a$, we have defined:
\begin{equation}
    \Gamma(\omega) = \omega_{M_1 \cdots M_r} \, \Gamma^{M_1 \cdots M_r}, \qquad g_{ab} = \frac{(x_a-z)(x_b-\bar{z}) + (x_b-z)(x_a-\bar{z})}{x_a - x_b},
\end{equation}
with unit weight in the wedge product, so that $\Gamma(\zeta \wedge f \wedge g) = \zeta_M f_{NP} g_{QR} \Gamma^{MNPQR}$. By \eqref{eq:d8-trace}, its contraction with $\mathcal{R}_{(4, 8)}$ is proportional to $\epsilon^{MNPQR} \zeta_M \,f_{NP} \,g_{QR}$.

The next ingredient is the bosonic correlator.
For three currents $J$, it contains only the exponentials, and with $x_{ij} = x_i - x_j$ it reads:
\begin{equation} \label{eq:d8-bosonic}
    \bigg\langle \prod_{i=1}^4 e^{2ik^{(i)} \cdot X(x_i)} \, e^{ip\cdot X(z)} \, e^{i Dp \cdot X(\bar{z})} \bigg\rangle = \prod_{i<j} |x_{ij}|^{2k^{(i)} \cdot k^{(j)}} \prod_{i=1}^{4} |z-x_i|^{2k^{(i)} \cdot p} \, |z-\bar{z}|^{p\cdot Dp/2}.
\end{equation}

For two currents $J$, the remaining leg $l$ contributes a factor $\zeta^{(l)} \!\cdot \partial X(x_l)$:
\begin{equation} \label{eq:d8-bosonic-dX}
    \begin{split}
        & \bigg\langle \zeta^{(l)} \!\cdot \partial X(x_l) \, \prod_{i=1}^4 e^{2ik^{(i)} \cdot X(x_i)} \, e^{ip\cdot X(z)} \, e^{i Dp \cdot X(\bar{z})} \bigg\rangle \\
        & \qquad = -\frac{i}{2} \, \bigg[ \sum_{i\neq l} \frac{2\zeta^{(l)} \!\cdot k^{(i)}}{x_l-x_i} + \zeta^{(l)} \!\cdot p \, \bigg( \frac{1}{x_l-z} + \frac{1}{x_l-\bar{z}} \bigg) \bigg] \\
        & \qquad \quad \times \bigg\langle \prod_{i=1}^4 e^{2ik^{(i)} \cdot X(x_i)} \, e^{ip\cdot X(z)} \, e^{i Dp \cdot X(\bar{z})} \bigg\rangle.
    \end{split}
\end{equation}
Finally, the ghost correlator reads:
\begin{equation}
    \big\langle c(x_1) \, c(x_3) \, c(x_4) \big\rangle = x_{13} \, x_{34} \, x_{14}.
\end{equation}

Putting everything together, we obtain the integrand of \eqref{eq:d8-gauge-fixed}.
The integral over $z$ has no divergences in the limit $p \to 0$, so we can set $p = 0$ in the integrand, where \eqref{eq:d8-bosonic} reduces to the Koba--Nielsen factor $x^{-s} (1-x)^{-t}$.
The integrals over $z$ that we need are:
\begin{equation}
\begin{split}
    \int_{\mathbb{H}} du \, dv \, \frac{v}{|z-x_a|^2 \, |z-x_b|^2} &= \frac{\pi^2}{2|x_a-x_b|}, \\
    \int_{\mathbb{H}} du \, dv \, \frac{v \, \big( 1, u, u^2, v^2 \big)}{|z|^2 \, |z-x|^2 \, |z-1|^2} &= \pi^2 \bigg( \frac{1}{2x(1-x)}, \frac{1}{2(1-x)}, \frac{1+x}{4(1-x)}, \frac{1}{4} \bigg).
\end{split}
\end{equation}
The remaining integrals over $x$ are those of the open-superstring amplitude:
\begin{equation} \label{eq:d8-x-integrals}
    \int_0^1 dx \, x^{-s-a} \, (1-x)^{-t-b} = \frac{\Gamma(1-s-a) \, \Gamma(1-t-b)}{\Gamma(2-s-t-a-b)},
\end{equation}
with $(a,b) = (1,0)$, $(0,1)$ and $(1,1)$. They equal $\Gamma(1-s) \, \Gamma(1-t)/\Gamma(1-s-t)$ times $-1/s$, $-1/t$ and $u/(st)$, respectively.

Restoring $\alpha'$, we find:
\begin{equation} \label{eq:d8-result}
    \mathcal{S}_{\mathrm{D8}}(1,2,3,4) = \mathcal{C} \, \frac{\Gamma(1-\alpha's) \, \Gamma(1-\alpha't)}{\Gamma(1-\alpha's-\alpha't)} \, \mathrm{K}(1,2,3,4),
\end{equation}
where the constant $\mathcal{C}$ contains $\mathcal{N}_{\mathrm{D8}}$ and $F_{5678}$, and the kinematic factor $\mathrm{K}$ is given by:
\begin{equation}\label{eq:d8-K}
\begin{split}
    \mathrm{K}(1,2,3,4) = {} & {-i} \, \epsilon^{MNPQR} \, \zeta^{(4)}_M \, \bigg[ M^{(2)}_{NP} \, M^{(3)}_{QR} \, \bigg( \frac{\zeta^{(1)} \!\cdot k^{(3)}}{t} - \frac{u}{st} \, \zeta^{(1)} \!\cdot k^{(2)} \bigg) \\
    & \phantom{{-i} \, \epsilon^{MNPQR} \, \zeta^{(4)}_M \, \bigg[} + M^{(1)}_{NP} \, M^{(3)}_{QR} \, \bigg( \frac{\zeta^{(2)} \!\cdot k^{(3)}}{t} - \frac{\zeta^{(2)} \!\cdot k^{(1)}}{s} \bigg) \\
    & \phantom{{-i} \, \epsilon^{MNPQR} \, \zeta^{(4)}_M \, \bigg[} + M^{(1)}_{NP} \, M^{(2)}_{QR} \, \bigg( \frac{u}{st} \, \zeta^{(3)} \!\cdot k^{(2)} - \frac{\zeta^{(3)} \!\cdot k^{(1)}}{s} \bigg) \bigg] \\
    & - \frac{i}{s} \, \epsilon^{MNPQR} \, \Big( 2 \, \zeta^{(4)}_M \, M^{(1)}_{NL} \, M^{(2)L}{}_{P} \, M^{(3)}_{QR} - \zeta^{(4)L} \, M^{(3)}_{LM} \, M^{(1)}_{NP} \, M^{(2)}_{QR} \Big) \\
    & - \frac{i}{t} \, \epsilon^{MNPQR} \, \Big( 2 \, \zeta^{(4)}_M \, M^{(2)}_{NL} \, M^{(3)L}{}_{P} \, M^{(1)}_{QR} + \zeta^{(4)L} \, M^{(1)}_{LM} \, M^{(2)}_{NP} \, M^{(3)}_{QR} \Big).
\end{split}
\end{equation}

Using momentum conservation and the conditions \eqref{eq:d8-open-data}, we can write \eqref{eq:d8-K} in terms of the tensors $M^{(i)}_{MN}$ of all four legs.
The amplitude \eqref{eq:d8-result} then becomes:
\begin{equation} \label{eq:d8-result-M}
\begin{split}
    \mathcal{S}_{\mathrm{D8}}(1,2,3,4) = {} & 2i \, \mathcal{C} \, {\alpha'}^{2} \, \frac{\Gamma(-\alpha's) \, \Gamma(-\alpha't)}{\Gamma(1-\alpha's-\alpha't)} \\
    & \times \biggg[
    \begin{aligned}
        &\epsilon^{M_3 M_1 N_1 M_2 N_2} \, \eta^{N_3 M_4} \, \eta^{N_4 Q} \, k_{Q}^{(2)} \\
        &+ \epsilon^{M_1 M_3 N_3 M_4 N_4} \, \eta^{N_1 M_2} \, \eta^{N_2 Q} \, k_{Q}^{(4)}
    \end{aligned}
    \biggg] \, \prod_{i=1}^{4} M_{M_i N_i}^{(i)}.
\end{split}
\end{equation}
This has the form \eqref{eq-S4odd} of our ansatz, with the tensor $F_{-}^{\cdots}$ of \eqref{eq-3-Fodd}, up to the normalisation.


\clearpage

\bibliographystyle{JHEP}
\bibliography{biblio}

\end{document}